\documentclass[11pt]{article}
\usepackage{3dgameagentbench}
\graphicspath{{figures/}}
\title{3DGameAgentBench: Evaluating Coding Agents\\
under Changing Game Requirements}
\author{%
  \fontsize{8.4}{10.5}\selectfont%
  \BA{Yuanhang Xiao}{1*\textdagger\textdaggerdbl},
  \BA{Weijia Zhang}{2*\textdaggerdbl},
  \BA{Qiyi Wang}{3*\textdaggerdbl},
  \BA{Dongming Zhang}{4*},
  \BA{Zetao Lian}{4*},
  \BA{Ruiqi Chen}{5*},
  \BA{Yuhang Tian}{4*},
  \BA{Haozhe Wang}{6*},\\
  \BA{Haotian Ren}{7*},
  \BA{Honglin Lin}{8*},
  \BA{Huanxuan Liao}{9*},
  \BA{Zichen Xu}{10*},
  \BA{Xiatao Sun}{2*},
  \BA{Shuo Lu}{9*},
  \BA{Yunyi Yang}{11*},
  \BA{Juanxi Tian}{12*},\\[1.305pt]
  \BA{Runkun Chen}{13},
  \BA{Liyang Li}{14},
  \BA{Jianyong Xia}{15},
  \BA{Guangyue Peng}{16},
  \BA{Cheng Yang}{17},
  \BA{Fanjunduo Wei}{14},
  \BA{Shijie\_Guo}{4},
  \BA{Ellis Xu}{18},
  \BA{Qiuhe Hong}{16},
  \BA{Yanjie Liang}{19},
  \BA{Chenxin Li}{1},
  \BA{Ming Xu}{20},
  \BA{Shubo Li}{4},
  \BA{Zequn Xie}{14},
  \BA{Haoyang Zhang}{16},
  \BA{Guanyu Jiang}{6},
  \BA{Qiliang Liang}{16},
  \BA{Shuwen Xu}{20},
  \BA{Haodong Li}{1},
  \BA{Zhenheng Tang}{6},
  \BA{Yanjun Zhao}{21},
  \BA{Hao Wang}{22},
  \BA{Bo Yue}{10},
  \BA{Xianpan Zhou}{14},
  \BA{Dubing Chen}{23},
  \BA{Zihan Wang}{24},
  \BA{Weijie Wang}{14},
  \BA{Pyuyi Chufeng Huang}{25},
  \BA{Yifan Zhou}{8},
  \BA{Hongbo Wang}{9},
  \BA{Tianfu Wang}{17},
  \BA{Hongshan Lin}{26},
  \BA{Junwei He}{20},
  \BA{Jianye Pang}{21},
  \BA{Junyi Zhu}{4},
  \BA{Yunhao Zhuang}{14},
  \BA{Zenghao Guan}{20},
  \BA{Wei Feng}{27},
  \BA{Chunji Lv}{4},
  \BA{Songhan Zuo}{28},
  \BA{Xinyi Huang}{4},
  \BA{Yuchen Li}{4},
  \BA{Xiuyuan Zhu}{20},
  \BA{Zihao Ji}{29},
  \BA{Muzhen Cai}{4},
  \BA{Siyuan Liang}{12},
  \BA{Yuan Liu}{30},
  \BA{Hao Wang}{4},
  \BA{Haoning Xu}{1},
  \BA{Xuanyi Liu}{16},
  \BA{Junlong Li}{31},
  \BA{Wenkui Yang}{20},
  \BA{Yuzhe Zhang}{16},
  \BA{Liyang Gao}{4},
  \BA{Quan He}{4},
  \BA{Siyuan Qiu}{8},
  \BA{Juntao Li}{30},
  \BA{Yupu Wang}{32},
  \BA{Meng Liu}{4},
  \BA{Ziyi Guo}{33},
  \BA{Dehan Li}{34},
  \BA{Jun Feng}{20},
  \BA{Xiao Cui}{35},
  \BA{Chenyue Wang}{4},
  \BA{Junhao Shi}{28},
  \BA{Bizhe Bai}{36},
  \BA{Dongyang Chen}{27},
  \BA{Jialin Zhang}{10},
  \BA{Yuzheng Xu}{4},
  \BA{Yifan Jiang}{14},
  \BA{Jiehang Zhong}{15},
  \BA{Diandian Zhang}{14},
  \BA{Donghao Zhou}{1},
  \BA{Yanzhe Liang}{31},
  \BA{Chen Huang}{27},
  \BA{Yucong Sun}{22},
  \BA{Haojie Hu}{8},
  \BA{Youxin Jiang}{1}%
}
\newcommand{\BenchAffiliations}{%
  \BI{1}{The Chinese University of Hong Kong}\hspace{.75em}
  \BI{2}{Yale University}\hspace{.75em}
  \BI{3}{Nanjing University}\hspace{.75em}
  \BI{4}{Independent Researcher}\hspace{.75em}
  \BI{5}{University of Michigan, Ann Arbor}\hspace{.75em}
  \BI{6}{Hong Kong University of Science and Technology}\hspace{.75em}
  \BI{7}{Beijing University of Posts and Telecommunications}\hspace{.75em}
  \BI{8}{Shanghai Jiao Tong University}\hspace{.75em}
  \BI{9}{Institute of Automation, Chinese Academy of Sciences}\hspace{.75em}
  \BI{10}{The Chinese University of Hong Kong, Shenzhen}\hspace{.75em}
  \BI{11}{Sun Yat-sen University}\hspace{.75em}
  \BI{12}{Nanyang Technological University}\hspace{.75em}
  \BI{13}{Carnegie Mellon University}\hspace{.75em}
  \BI{14}{Zhejiang University}\hspace{.75em}
  \BI{15}{Southeast University}\hspace{.75em}
  \BI{16}{Peking University}\hspace{.75em}
  \BI{17}{The Hong Kong University of Science and Technology, Guangzhou}\hspace{.75em}
  \BI{18}{Tencent}\hspace{.75em}
  \BI{19}{Shandong University}\hspace{.75em}
  \BI{20}{University of Chinese Academy of Sciences}\hspace{.75em}
  \BI{21}{Xi'an Jiaotong University}\hspace{.75em}
  \BI{22}{City University of Hong Kong}\hspace{.75em}
  \BI{23}{University of Macau}\hspace{.75em}
  \BI{24}{Northeastern University, China}\hspace{.75em}
  \BI{25}{Sichuan University}\hspace{.75em}
  \BI{26}{Columbia University}\hspace{.75em}
  \BI{27}{Tsinghua University}\hspace{.75em}
  \BI{28}{Fudan University}\hspace{.75em}
  \BI{29}{Rezona Lab}\hspace{.75em}
  \BI{30}{The University of Hong Kong}\hspace{.75em}
  \BI{31}{The Hong Kong Polytechnic University}\hspace{.75em}
  \BI{32}{Duke University}\hspace{.75em}
  \BI{33}{Huazhong University of Science and Technology}\hspace{.75em}
  \BI{34}{South China University of Technology}\hspace{.75em}
  \BI{35}{University of Science and Technology of China}\hspace{.75em}
  \BI{36}{Fudan University \& Shanghai Innovation Institute}%
}
\begin{document}
\BenchFrontPage
\clearpage

\begin{abstract}
Coding agents now build playable 3D games over many turns of dialogue, where users add new requirements and revise or withdraw earlier ones.
When a feature disappears, the agent may have followed a request to remove it or broken it while adding something else.
Testing only the latest request can miss the loss. Reusing every earlier test can penalize a change the user requested.

We introduce \mbox{\bench}, a benchmark that follows 65 browser-based 3D games through 529 user requests.
We track when each requirement takes effect, changes or expires.
The rules still in force at each saved build determine what to test and what each test should expect.
We rank agents on the delivered games and replay selected tests across builds to determine when failures first appear and whether requested changes persist.

Among 25 agent configurations, the top two switched places when we added tests for earlier requirements still in force.
We evaluated 1,525 builds with both earlier and final-turn tests.
Of the 53 that passed every final-turn test, \textbf{25} failed at least one earlier test.
We traced the failures in 18 of these 25 builds back through earlier versions: in 17, the defect persisted from the first checkpoint we tested through delivery.
None of these replays confirmed a regression.
In a separate study of 19 rule changes, 72 of 76 runs met the new rule when it took effect.
All 72 met it at every subsequent check through delivery.
\end{abstract}

\section{Introduction}
\label{sec:intro}
\begingroup
\setlength{\parskip}{0.2\baselineskip}
\setlength{\intextsep}{6pt}

In \emph{Vertical Limit}, the user withdrew a stamina bonus but still required climbing instructions.
One agent removed the bonus. Another lost the instructions while adding route selection (Figure~\ref{fig:t089-comparison}).

Across 27 builds, testing stamina drain against the original value would flag 18. Keeping the original percentage bonus would flag three. All 27 met the rule in force at the time (Figure~\ref{fig:hb-chalk}).
\emph{How well can coding agents develop a game over many turns as users add, revise or withdraw requirements?}

\begin{figure}[htbp]
\centering
\includegraphics[width=0.95\linewidth]{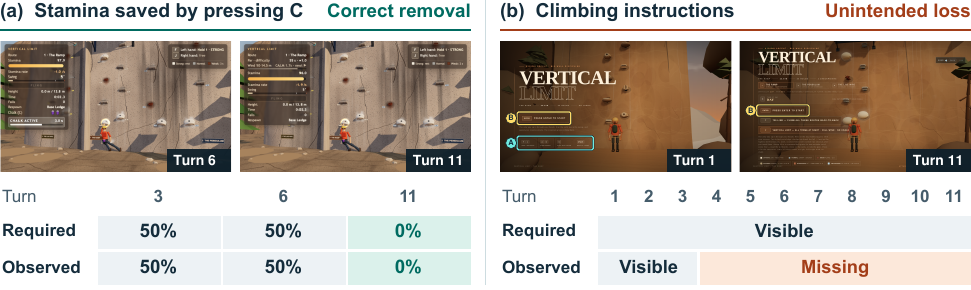}
\caption{\textbf{A correct removal and a lost feature in \emph{Vertical Limit} (T089).}
(a) Claude-Opus-5.5 removed the bonus on request (Figure~\ref{fig:hb-chalk}).
(b) DeepSeek-V4.1-Flash-1017 added route selection but lost the required instructions (A). The start prompt (B) remained (unscored screen review, Figure~\ref{fig:ready-loss}).}
\label{fig:t089-comparison}
\end{figure}

Coding agents build web interfaces \citep{cookie2026}, 3D scenes \citep{code4scene2026} and games \citep{opengame2026,webgamebench2026}.
GameDevBench and GameCraft-Bench test fixed specifications \citep{gamedevbench2026,gamecraft2026}.
GameOpt checks accumulated requirements at delivery \citep{gamexpert2026}. AAAWorld follows player ratings over four rounds \citep{zhou2026aaaworld}.

We introduce \bench, a benchmark of 65 games developed over 5--11 turns each.
We score 25 configurations on 1,071 tests at delivery. For selected behaviors, we replay the same interaction across builds, updating the expected outcome when the user changes the rule.

We ask four research questions.

\hyperref[sec:rq1]{\textbf{RQ1.}} How often do builds that pass every final-turn test fail a test of an earlier rule still in force?

\hyperref[sec:rq2]{\textbf{RQ2.}} When do failures first appear, and do requested changes persist across later edits?

\hyperref[sec:rq3]{\textbf{RQ3.}} How sensitive are agent rankings to the choice of tests and games?

\hyperref[sec:rq4]{\textbf{RQ4.}} How closely do the rankings agree with player preferences in blind playtests?

\clearpage
\endgroup
\section{Related Work}
\label{sec:related}

\begin{table}[htbp]
    \centering
    \scriptsize
    \setlength{\tabcolsep}{3pt}
    \renewcommand{\arraystretch}{1.15}
    \begin{tabularx}{\linewidth}{@{}Y l c c l c c c@{}}
    \toprule
    \textbf{Benchmark} & \textbf{Domain} & \textbf{Multi-} & \textbf{Rev./} & \textbf{Eval Timing} &
    \textbf{Lost vs.} & \textbf{Visual /} & \textbf{Abstain \&} \\
     &  & \textbf{Turn} & \textbf{Ret.} &  & \textbf{Unmet} & \textbf{Play} & \textbf{Trans.\ Val.}
     \\
    \midrule
    EvoCode-Bench \citep{evocode2026} & Code & \checkmark & \checkmark & Per-round (fail-stop) &
    $\circ$ & -- & -- \\
    FeatureLoop \citep{featureloop2026} & Code & \checkmark & -- & Per-round & \checkmark & -- & --
    \\
    FeatureArc \citep{featurearc2026} & Code & \checkmark & $\circ$ & Per-stage & \checkmark & -- &
    -- \\
    \midrule
    WebGame / Spec2Game \citep{webgamebench2026,spec2game2026} & Games & -- & -- & Final only & -- &
    \checkmark & -- \\
    IGMBench / Code4Scene \citep{igmbench2026,code4scene2026} & 3D / worlds & 1 edit & $\circ$ &
    Pre/post edit & $\circ$ & \checkmark & -- \\
    GameXpert (GameOpt) \citep{gamexpert2026} & Games & \checkmark & $\circ$ & Final only & -- &
    \checkmark & -- \\
    Interaction-as-a-Judge \citep{interactionjudge2026} & Web / games & traces & $\circ$ &
    Per-version & -- & \checkmark & $\circ$ \\
    \midrule
    \textbf{\bench\ (Ours)} & \textbf{3D Web} & \textbf{\checkmark} & \textbf{\checkmark} &
    \textbf{Intro + Final$^{*}$} & \textbf{\checkmark} & \textbf{\checkmark} & \textbf{\checkmark}
    \\
    \bottomrule
    \end{tabularx}
    \caption{Comparison with the closest related benchmarks.
    \textbf{Rev./Ret.}: explicit requirement revision and retirement (including absence checks).
    \textbf{Lost vs.\ Unmet}: separates initially satisfied requirements later broken from those
    unmet at both endpoints without halting trajectories.
    \textbf{Abstain \& Trans.\ Val.}: abstains on insufficient/conflicting evidence and validates
    paired transitions via blind human review (Section~\ref{sec:e3}).
    Symbols: \checkmark\ supported, $\circ$ partial or different scope, -- not supported.
    $^{\dagger}$Fixed specification across feedback rounds.
    $^{*}$Plus full intermediate-round evaluation on a task subset (Section~\ref{sec:e2}).}
    \label{tab:related_bench}
    \end{table}

\paragraph{Multi-turn coding and requirement retention.}
SpecPath varies the sequence of requests while holding the final contract fixed \citep{wu2026specpath}.
A test of that contract can reveal a defect without telling us when it arose.
EvoCode-Bench includes conflicting requests, but its main protocol stops at the first failed turn \citep{evocode2026}.
FeatureLoop tracks retention as specifications accumulate \citep{featureloop2026}. FeatureArc follows successive stages without test feedback or rollback \citep{featurearc2026}.
Regression Accumulation examines how later edits break earlier behavior \citep{regressaccum2026}.
In a game, a change to a rule can also change what counts as success.
In \emph{Vertical Limit}, pressing C should first conserve stamina and later have no effect.
Replaying the same keypress under the two rules distinguishes a requested removal from a failure (Figure~\ref{fig:hb-chalk}).

\paragraph{Game development and editing.}
WebGameBench, Spec2Game and A2Z GameSpec-Bench test games against fixed specifications \citep{webgamebench2026,spec2game2026,a2z2026}.
IGMBench and Code4Scene check what survives a targeted edit \citep{igmbench2026,code4scene2026}.
GameXpert-Bench's GameOpt follows six requests in a persistent repository and tests accumulated requirements at delivery \citep{gamexpert2026}.
AAAWorld tracks changes in player ratings across rounds \citep{zhou2026aaaworld}.
Our unit of comparison is a behavior governed by a particular version of a rule (Table~\ref{tab:related_bench}).
Unlike systems that use regression feedback to improve a game \citep{rsigame2026}, we withhold the tests and verdicts from the agent.

\paragraph{Behavioral evidence and transition validity.}
Prior game evaluators prepare local preconditions to reach costly states
\citep{a2z2026,gamegenverifier2026,wang2026rationalrewards}, require declared observation interfaces
before generation \citep{gameasg2026,worldcoder2026,wang2026searchgen}, separate evidence
collection from judgment with an unverifiable outcome on multi-version
requirements \citep{interactionjudge2026}, and validate single verdicts
against controls or human references \citep{gamelogic2026,swegame2026,wang2026reverseengineered}.
While most \bench\ tasks request a lightweight live-state export, the evaluator
adapts a disposable copy of each checkpoint on its own side; prepared states
never count as success, and tested behavior must arise from native browser
input.
To prevent judge noise from appearing as spurious regressions, \bench\ requires
agreement between independent judgments on the same archived evidence and extends blind human validation to matched
introduction-to-end transitions.

\clearpage
\section{The Benchmark: Tasks and Requirement Lifecycles}
\label{sec:corpus}
\begin{figure}[htbp]
\centering
\includegraphics[width=\linewidth]{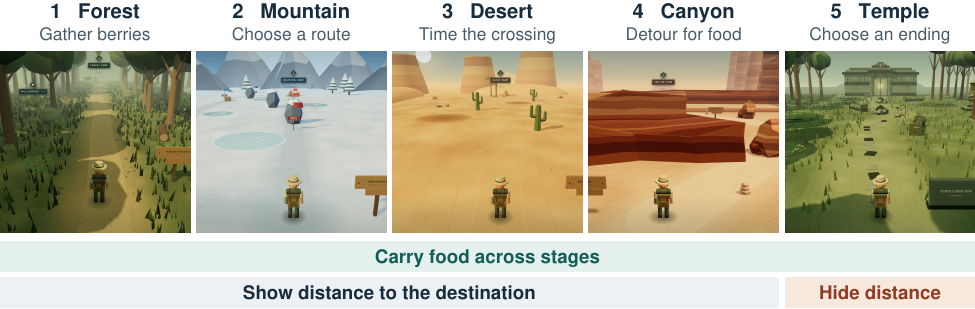}
\caption{Five GPT-6-Astra builds of \emph{Expedition Survival} (T145) at startup. Bars mark active requirements. Turn~5 removes the distance display. Testing food carryover requires playing across a stage boundary.}
\label{fig:expedition}
\end{figure}

An agent builds one game over 5--11 requests (median nine).
Figure~\ref{fig:expedition} follows the five versions of
\emph{Expedition Survival}.

\subsection{Task definition}
\label{sec:task}
The protocol calls for agent $s$ to continue the session and edit the same workspace. We save a build after each turn (labeled Round in some figures).
At turn $t$, request $u_t$, workspace $G_{t-1}$ and conversation history $h_{t-1}$ yield a playable build $G_t=s(u_t\mid G_{t-1},h_{t-1})$.
The workspace starts with Three.js and no game. Each build must run offline in Chromium from \texttt{index.html}.
In 61 games the first request specifies a live state interface, \texttt{\_\_arena\_state}.
Future requests, scoring tables and verdicts remain hidden.

The 65 initial requests specify rules, controls, scene and camera. They apply across 464 follow-ups unless revised.
Median lengths are 4,567 and 3,248 non-whitespace Unicode characters, counting English, Chinese, Markdown and code.

\paragraph{Requirement versions.}
A requirement version $q$ first applies to build $G_{a_q}$. If the user revises or withdraws it at turn $r$, its last applicable build is $G_{r-1}$.
Let $T$ denote the final turn. If $a_q<T$ and $q$ remains in force through delivery, we can compare $G_{a_q}$ and $G_T$ under the same rule.

A removal request can require a feature to stay absent.
In T145 we can check that the distance display is gone at delivery (Turn~5), when the user requested its removal.
In T091 the user withdrew the projected course in Turn~4. None of the next seven requests repeated that instruction. We checked that the course stayed hidden through Turn~11.

\paragraph{Public and hidden requirements.}
Public checks cover requirements stated in the requests. Hidden checks cover implicit requirements at delivery.
For example, restarting T145 after collecting treasure should clear the completion message.
Agents never see the test suite. Hidden checks have no earlier verdict.

\subsection{Task suite}
\label{sec:suite}
Each parent row records a requirement. Its atomic checks specify observable properties.
The public tables contain 4,805 parent rows and 25,291 checks,
counting each occurrence. At delivery 460 hidden rows add 733
checks (Table~\ref{tab:corpus}).

\begin{table}[!ht]
\centering\small
\setlength{\tabcolsep}{4pt}
\renewcommand{\arraystretch}{1.06}
\begin{tabularx}{\linewidth}{@{}Yrr@{}}
\toprule
 & All games & \emph{Expedition Survival} \\
\midrule
Games & 65 & 1 \\
Requests & 529 & 5 \\
Turns per game (range) & 5--11 & 5 \\
\midrule
\multicolumn{3}{@{}l}{\textit{Original requirement tables}} \\
Public parent rows across turns & 4,805 & 48 \\
Public checks across turns & 25,291 & 213 \\
Hidden parents at delivery & 460 & 2 \\
Hidden checks at delivery & 733 & 2 \\
\midrule
\multicolumn{3}{@{}l}{\textit{Checks used to evaluate final builds}} \\
Final-turn checks & 580 & 11 \\
Earlier-turn checks & 491 & 10 \\
Checks across both suites & 1,071 & 21 \\
Scoring modules & 443 & 7 \\
\midrule
\multicolumn{3}{@{}l}{\textit{Available builds by analysis}} \\
Builds evaluated at delivery & 1,625 & 25 \\
Configurations in the revision replay & 4 & 4 \\
Checkpoints in those four archives & 2,116 & 20 \\
\bottomrule
\end{tabularx}
\caption{The original tables count each occurrence of a check. The scoring suites count distinct tests, once each regardless of the number of configurations or judges.}
\label{tab:corpus}
\end{table}

The final-turn suite contains 249 public and 331 hidden tests in 199 modules across 65 games.
The earlier-turn suite adds 491 public tests in 244 modules across 61 games.

\paragraph{Selecting earlier tests.}
We screened public checks on four pilot builds per game (Appendix~\ref{app:trajectory}). A check needed at least three binary verdicts, including a pass and a failure.

Of 740 candidates from 62 games, we kept 491 after checking for overlap and applicability. All 491 distinguish pilot builds. Appendix~\ref{app:diagnosis} examines three disputed rules.

\paragraph{How far back do the tests reach?}
Tests began 1--10 turns before delivery (median 4). The gap was at least four turns for 306 tests in 56 games and at least seven for 138 tests in 31 games.

The 491 tests originated in 234 of 464 pre-delivery turns. Across nine configurations, we recorded verdicts in 406 of those 464 turns, including unresolved checks. For the adjacent-turn study we added a test at each of the 230 turns where none began (Appendix~\ref{app:paired}).

\paragraph{When do requirements change?}
For one revision or withdrawal in each of 55 games, we measured the interval from introduction to revision ($r-i$) and the remaining turns ($T-r$). Of 30 changes to rules at least four turns old, 29 came in the last two turns. Only U009 left at least two later requests (Table~\ref{tab:timing}).

\begin{table}[htbp]
\centering\small
\begin{tabular}{@{}l*{3}{>{\centering\arraybackslash}p{.13\linewidth}}r@{}}
\toprule
& \multicolumn{3}{c}{Requests after the revision ($T-r$)} & \\
\cmidrule(lr){2-4}
Gap $r-i$ & 0 & 1 & $\geq 2$ & Total \\
\midrule
1--3 turns & 4 & 3 & 18 & 25 \\
At least 4 turns & 17 & 12 & \cellcolor{BenchTint}\textbf{1} & 30 \\
\midrule
Total & 21 & 15 & 19 & 55 \\
\bottomrule
\end{tabular}
\caption{Revision timing. We replayed all 19 cases with at least two later requests (Section~\ref{sec:replay}).}
\label{tab:timing}
\end{table}

\section{Evaluation: From Human Requirements to Atomic Tests}
\label{sec:method}
\subsection{From a requirement to a test}
\label{sec:run}
Each test fixes the starting state, input, expected effect, tolerance and admissible evidence (Appendix~\ref{app:atoms}). At each turn, all configurations face the same tests.

\clearpage
\begin{figure}[!ht]
\centering
\includegraphics[width=\linewidth]{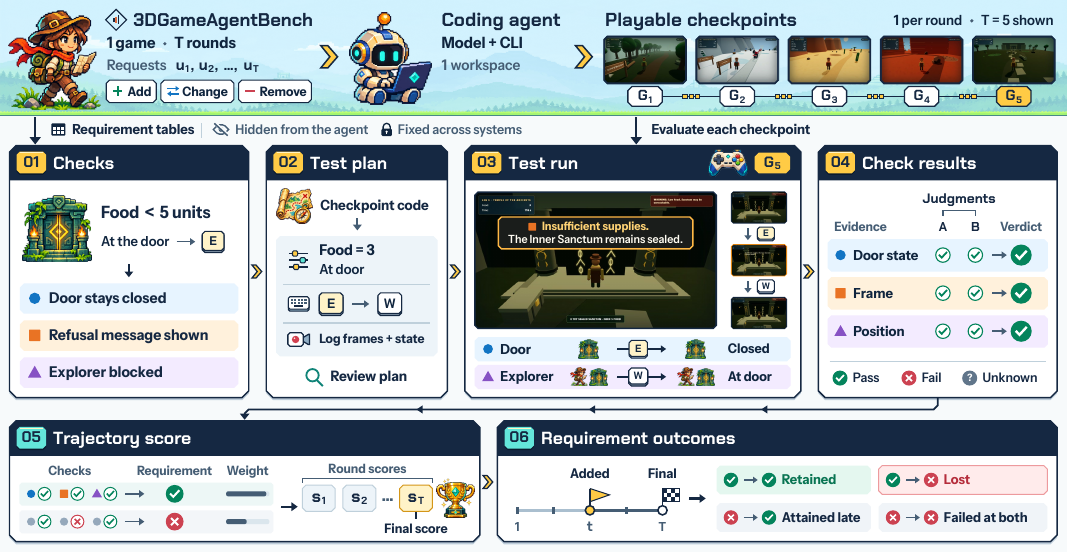}
\caption{Panels 1--4 illustrate a browser test in T145. Panels 5--6 show how to track selected tests across builds. Only the delivered build enters the rankings. A pass followed by a failure (\emph{Lost}) calls for verification under the same rule.}

\label{fig:method}
\end{figure}

In T145 the explorer stands within three units of a door that requires five food units. With only three, pressing E should elicit a refusal. Pressing W should leave the explorer outside.

A reviewed script starts a fresh game and sends live inputs (Figure~\ref{fig:method}). In the nine-configuration study, Step-5 could also rely on source code alone (Appendix~\ref{app:diagnosis}).

\paragraph{Updating the expected behavior.}
In \emph{Vertical Limit} (T089), pressing C while hanging should halve stamina drain for five seconds under the original rule.

Turn~6 raised the base rate. Turn~11 kept that rate and removed the bonus.
We replayed Turns~3--11 for GPT-5.6-Sol, Claude-Opus-5 and Claude-Opus-5.5.
For each build, we compared a one-handed hang with and without a C keypress.
The expected ratio of the rate with C to the rate without C was 0.5 in Turns~3--10 and 1 in Turn~11.

\begin{figure}[htbp]
\centering
\includegraphics[width=.89\linewidth]{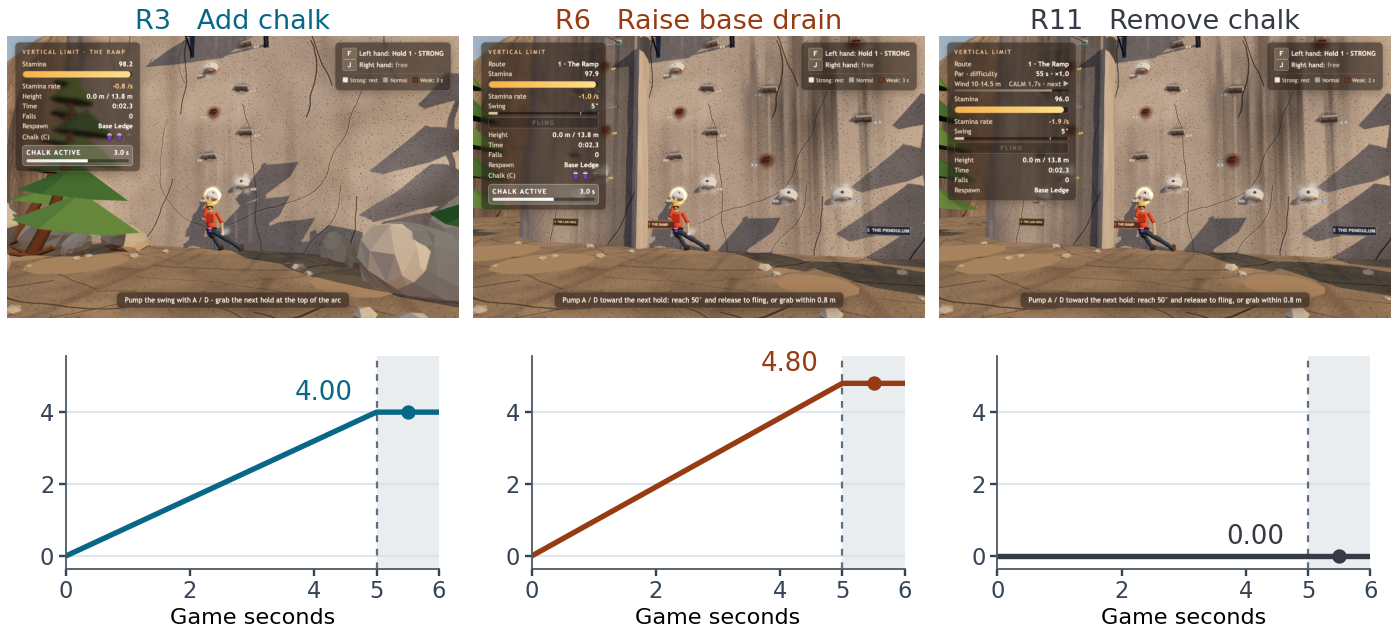}
\caption{The vertical axes show cumulative stamina saved by pressing C
relative to the no-key control in Claude-Opus-5.5 (T089). Pressing C halved the drain rate from 1.60 to 0.80 units per game second in Turn~3 and from 1.92 to 0.96 in Turn~6. In Turn~11 both runs drained 1.92. We measured rates 0.2--4.8 game seconds after the input or matched control time. Tolerances of 0.01, 0.02 and 0.05 in rate or ratio units gave the same counts.}
\label{fig:hb-chalk}
\end{figure}

We compared three scoring rules on the same paired runs from 27 builds. A test that kept the
Turn~3 rate of 0.80 units per game second would flag 18 builds. A test that
kept the halving rule would flag three. The turn-specific expectation
flagged none (Figure~\ref{fig:hb-chalk}).

\paragraph{Updating the test route.}
In \emph{Polarity Blade} (T099), the required firing interval stayed the same.
We timed consecutive shots by the same archer in the opening encounter in Turn~2 and on the second level in Turn~10.
Across two configurations, all 15 intervals measured 2.4 game seconds. Replaying just the opening encounter would have missed the archer at delivery.

\subsection{From evidence to a verdict}
For each case, the reference scene evaluator makes two calls on the same evidence.
A split between \pass\ and \fail\ can trigger a third call.
A verdict requires a strict majority of the scheduled votes. For example, one pass and one rejected vote leave a two-call case unresolved.
A parent requirement passes if all required cases pass, fails if any fails and remains unresolved otherwise.
The checkpoint score is the fraction of applicable parent weight that passes.
Section~\ref{sec:setup} describes how we handle disagreements between judge models.

\section{Scores and Requirement Outcomes}
\label{sec:metrics}
We count observed failures at delivery (RQ1) and trace selected cases through saved builds (RQ2). We use fitted scores to compare rankings across test suites (RQ3) and with player choices (RQ4).

For an earlier rule still in force with observations at both endpoints, we compare the verdict at introduction ($x$) with the verdict at delivery ($y$). Let $n_{xy}$ count these pairs (Table~\ref{tab:outcomes}).

\Needspace{4\baselineskip}
Among pairs with two decided verdicts, $n_{PP}/(n_{PP}+n_{PF})$ is the share of initial passes retained at delivery. Among final failures with known starts, $n_{PF}/(n_{PF}+n_{FF})$ is the share of apparent losses.
Including unresolved starts gives $N_F=n_{PF}+n_{FF}+n_{UF}$ final failures. The share of apparent losses then lies between $n_{PF}/N_F$ and $(n_{PF}+n_{UF})/N_F$.

\begin{table}[htbp]
\centering\small
\begin{tabularx}{\linewidth}{@{}lccY@{}}
\toprule
Outcome & At introduction & At delivery & Interpretation \\
\midrule
Retained & $P$ & $P$ & An intervening failure is possible. \\
Apparent loss & $P$ & $F$ & Recheck both verdicts in comparable game states. \\
Failed at both & $F$ & $F$ & Temporary success remains possible. \\
Attained late & $F$ & $P$ & Satisfied by delivery after an initial failure. \\
Undetermined & \multicolumn{2}{c}{either is $U$} & Separate missing and inconclusive tests. \\
\bottomrule
\end{tabularx}
\caption{Outcomes under one rule. $P$, $F$ and $U$ denote pass, fail and unresolved.}
\label{tab:outcomes}
\end{table}

\Needspace{12\baselineskip}
\section{Experiments}
\label{sec:experiments}

\subsection{Experimental Setup}
\label{sec:setup}\label{sec:systems}

\paragraph{Games and agents.}
We evaluated 25 model--harness configurations from twelve model providers using twelve coding harnesses (Table~\ref{tab:main}).
Each configuration produced one build for each of the 65 games, giving 1,625 deliveries.
We applied each game's own tests to its final build.
Together, the 65 games contribute 1,071 tests in 443 functional modules per configuration.
The 580 final-turn tests cover all 65 games. The 491 earlier-turn tests cover 61, giving 1,525 builds with both kinds of test.
Appendix~\ref{app:profiles} reports resource use and results by subsystem and genre.

\paragraph{Verdicts.}
The protocol calls for independent \pass, \fail, or \unknown\ verdicts from Step-5 and GPT-6.1-Terra.
The primary score uses the released Step-5 verdicts after adjudication of opposing binary judgments. A decision can enter the score even if the other judge abstains (Appendix~\ref{app:protocol}).
Section~\ref{sec:rq4} compares rankings with blind player choices. The separate longitudinal evaluation in Section~\ref{sec:intermediate} contributes no scores to the leaderboard.

\paragraph{Scores.}
For each suite (overall, earlier-turn and final-turn), we fit a regularized one-parameter logistic item response model (1PL-IRT) to the decided verdicts.
For \textbf{Module Score}, our primary metric, we multiply fitted pass probabilities within each module and average across modules.
For \textbf{Atom Pass}, we average test values, using 1 for a pass, 0 for a failure and the fitted probability for an unresolved test.
\textbf{Game Pass} averages the within-game products of these values. A single observed failure gives that game zero credit (Appendix~\ref{app:protocol}).

\subsection{What Do Final-Turn Tests Miss? (RQ1)}
\label{sec:rq1}\label{sec:e2}

\begin{figure}[htbp]
\centering
\includegraphics[width=\linewidth]{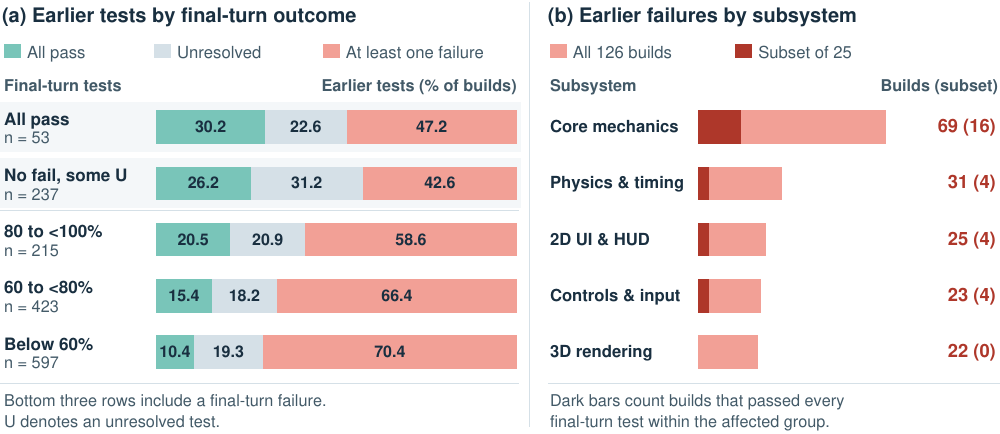}
\caption{\textbf{Earlier requirements at delivery.}
(a) Earlier tests failed in 25 of 53 builds that passed every final-turn test and in 101 of 237 with unresolved final-turn tests but no final-turn failure. For the other 1,235 builds, tiers use pass rates among decided final-turn tests.
(b) The dark bars show how many of the 126 affected builds passed every final-turn test. A build can fail in several subsystems.}
\label{fig:multiturn}
\end{figure}

\paragraph{Earlier failures at delivery.}
Of the 64 deliveries that passed every final-turn test, 53 also had earlier tests.
These 53 came from ten games and faced a median of two final-turn tests, compared with nine across all 1,525 deliveries.
Of the 53, \textbf{25 failed at least one earlier test}, 16 passed every earlier test and 12 had unresolved verdicts with no failure (Figure~\ref{fig:multiturn}a).
Counting none or all of the 12 as failures gives 25--37 affected deliveries. These counts use no imputed scores.

\begin{figure}[htbp]
\centering
\includegraphics[width=0.98\linewidth]{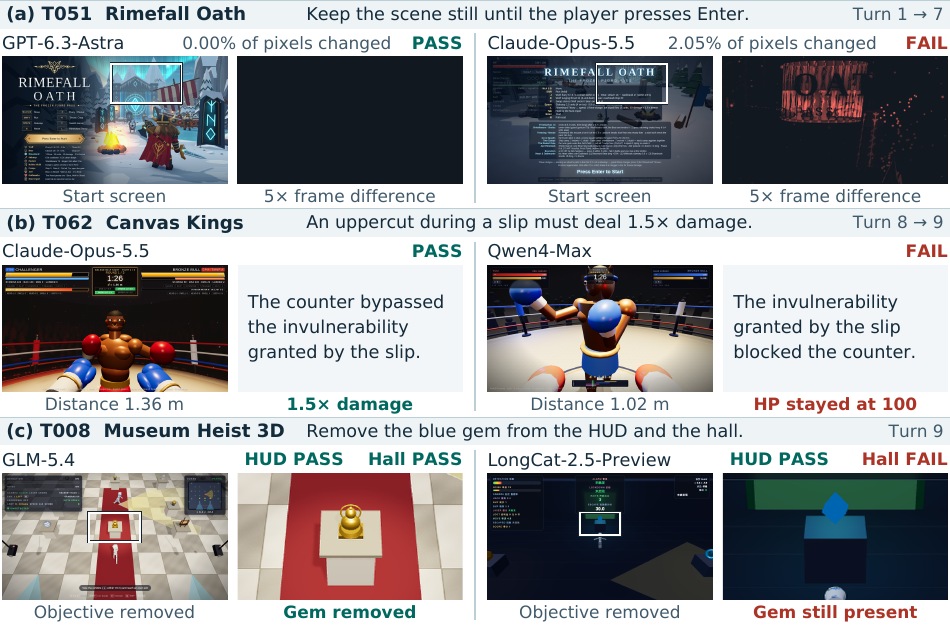}
\caption{\textbf{Tests of behavior behind the interface.}
Panels (a) and (b) show public requirements missed by the final-turn suite. See also Figure~\ref{fig:case-delivery}.
(a) Scene motion behind the start screen in T051, with $5\times$ magnified differences between frames.
(b) An uppercut should bypass the protection a slip normally grants in T062.
(c) Two Turn~9 tests in T008 check the objective text and the gem separately.}
\label{fig:casestudy}
\end{figure}

\Needspace{6\baselineskip}
\paragraph{A readable overlay can hide a moving scene.}
In \emph{Rimefall Oath} (T051), 23 of 25 builds passed the final legibility test. In 13 of those 23, the scene moved before the player pressed Enter (Figure~\ref{fig:casestudy}a). Excluding T051, 12 of 30 deliveries failed an earlier test. Those 12 span six games and ten configurations. Excluding T051 and T014, with one and two final tests respectively, left 18 deliveries in eight games. \textbf{Nine failed an earlier test in five of those games.}

\Needspace{6\baselineskip}
\paragraph{How widely do the failures occur?}
Among 237 builds with unresolved final-turn tests and no final-turn failure, 101 failed an earlier test. In all, earlier tests flagged 126 of 290 builds with no final-turn failure, spanning 34 games and 24 configurations. Core mechanics accounted for 221 of 491 earlier tests and affected 69 of 126 builds, including 16 of the original 25 (Figure~\ref{fig:multiturn}b).

\paragraph{What must be checked in the running game?}
\label{sec:casestudy}
Five T062 builds passed every final-turn test.
Two of them, MiniMax-M4 and MiniMax-M3.1-Flash-Preview, failed the Turn~8 counter-uppercut test.
An uppercut that hits a slipping opponent should deal $1.5\times$ damage.
Figure~\ref{fig:casestudy}b illustrates the same failure in another build. Qwen4-Max's punch left the opponent at 100 HP.

In \emph{Museum Heist 3D} (T008), six of 25 configurations removed the objective text but left its gem in the hall (Figure~\ref{fig:casestudy}c). These two checks both belong to the final turn. Three other final-turn tests were unresolved for all 25 configurations, so T008 contributes no builds to the 53 above.

\subsection{When Did the Failure First Appear? (RQ2)}
\label{sec:rq2}\label{sec:replay}

\paragraph{Tracing the failures from RQ1.}
The 25 affected deliveries accounted for 33 failed configuration--test pairs.
We replayed 20 pairs from 18 deliveries, starting at each test's recorded source turn (Table~\ref{tab:targeted}).
Of the 20 pairs, 18 failed at every check, one passed throughout and one remained unresolved.
The 18 persistent failures occurred in 17 deliveries. Thirteen showed motion before Enter in every build of T051.
The other four came from T062 and U019.
None of these replays established a regression, which requires a prior success under the same rule.
The remaining 13 pairs from seven deliveries have no such replay.

\begingroup
\setlength{\intextsep}{7pt}
\begin{table}[htbp]
\centering
\caption{\textbf{Revision outcomes across four archives.}
The first row covers 520 checks. The next two are subsets.
Cells count \pass/\fail/\unknown\ outcomes. Reg.\ counts confirmed regressions.
The final two rows summarize separate audits (Appendix~\ref{app:trajectory}).}
\label{tab:rq3_replay}
\begingroup\footnotesize
\renewcommand{\arraystretch}{1.06}
\setlength{\tabcolsep}{3.5pt}
\begin{tabular*}{\linewidth}{@{\extracolsep{\fill}}l r cccc r@{}}
\toprule
\textbf{Cohort} & \textbf{Traj.} & \textbf{Before (Old)} & \textbf{At Rev.} & \textbf{Intervening} & \textbf{Delivery} & \textbf{Reg.} \\
\midrule
All revisions (19 games) & 76 & 179/0/9 & 72/1/3 & 176/1/3 & 72/1/3 & 0 \\
No reminder (14 games) & 56 & 131/0/9 & 52/1/3 & 112/1/3 & 52/1/3 & 0 \\
$\geq$3 later turns (11 games) & 44 & 116/0/0 & 44/0/0 & 148/0/0 & 44/0/0 & 0 \\
\midrule
\multicolumn{6}{l}{\textit{Targeted RQ1 trace} (4 games, 20 pairs, 114 tests): 18 fail throughout (13 \textit{T051}), 1 pass, 1 \textsc{unk}} & 0 \\
\multicolumn{6}{l}{\textit{Cross-turn audit} (9 games, 168 pairs): 1 drop (\textit{T110}); same defect in both builds} & 0 \\
\bottomrule
\end{tabular*}\endgroup
\end{table}

\Needspace{6\baselineskip}
\paragraph{A new rule sets a new baseline.}
Turn~8 of U009 required anti-air infantry to ignore ground targets. In Turns~8--10, Claude-Opus-5, outside the leaderboard, dealt no damage but moved 5.40 units toward a target six units away (Figure~\ref{fig:revision-windows}b). In a separate run, GPT-6.3-Astra stayed still and retained its aerial attack (Figure~\ref{fig:case-command}). A damage check alone would have passed both.

\begin{figure}[htbp]
\centering
\includegraphics[width=0.98\linewidth]{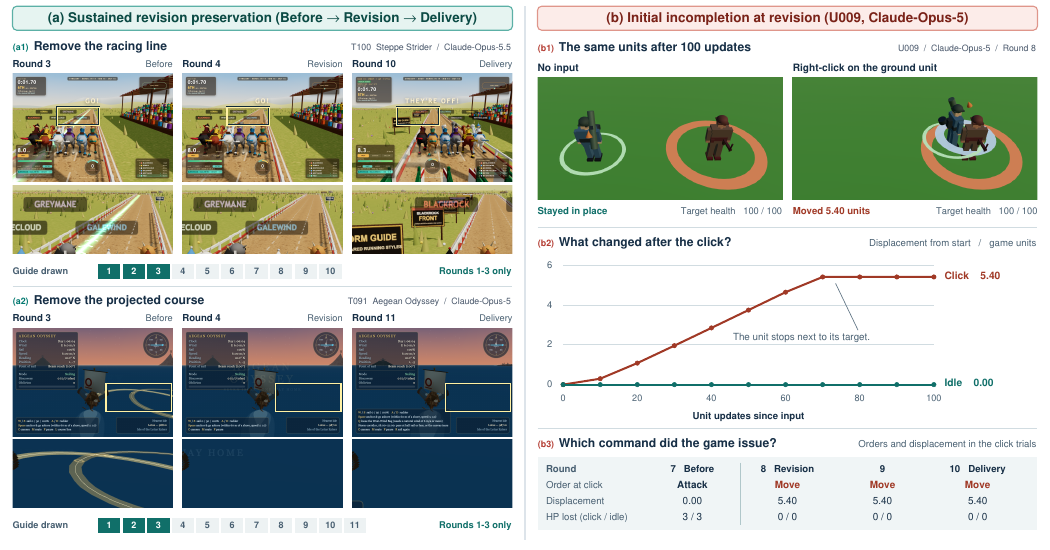}
\caption{\textbf{Testing a revision when it takes effect.}
(a) Both removals persist. The user repeated the request only in T100.
(b) In U009, Claude-Opus-5's unit approaches the target after a right-click without dealing damage. It stays still in the idle control.}
\label{fig:revision-windows}
\end{figure}

\paragraph{Following the new rule through delivery.}
We followed 19 changes in four archives, with two to seven later requests per change. Of 76 trajectories, 72 passed when the revision took effect. All 72 passed every later check through delivery (Table~\ref{tab:rq3_replay}). One failed at revision in U009 and three were unresolved in T014. Without reminders, 52 of 56 sustained the change (Figure~\ref{fig:revision-windows}a).

\paragraph{When verdicts and behavior diverge.}
In T110, the only apparent loss in a separate audit of 168 pairs, both builds had the same aiming defect. The initial pass was wrong (Appendix~\ref{app:audit}).
An unscored review of Step-5's T062 builds showed the reverse. Incomplete control instructions made the composite check fail at both endpoints, yet the full start prompt was visible in Turns~1--8 and gone in Turn~9 (Figure~\ref{fig:boxing-ready}).

\endgroup
\subsubsection{What do intermediate builds reveal?}
\label{sec:intermediate}
The revision replays above start when the user changes a rule. They test whether agents implement the new behavior and preserve it.
A separate study tracks the 491 tests selected for earlier requirements. Step-5 evaluated each test on nine configurations from its recorded introduction through delivery. Each of the 4,419 traces follows one test on one configuration.

We used verdicts from this study at both endpoints. We matched the delivery verdicts to the scoring archive by configuration, game and test. Of 4,419 pairs, 201 had opposite binary verdicts and 880 differed because one verdict was unresolved. Appendix~\ref{app:midpoint} repeats the midpoint analysis with a delivery pass in both archives.

\clearpage
\paragraph{What survives seven more edits?}
Seven turns is the longest follow-up available for at least half the 61 games. In 31 games, 138 tests qualified. Of 1,242 traces, 1,000 passed at introduction (Table~\ref{tab:seven}).
At the seventh follow-up, \textbf{834 passed}. Of these, \textbf{662 passed at every check}, 65 had an intervening failure and 107 had unresolved verdicts but no failure.

\begin{table}[!htbp]
\centering\small
\caption{\textbf{Seven edits after an initial pass.} Each column tracks the same 1,000 traces. The first row describes one turn. The last three summarize all checks through that turn.}
\label{tab:seven}
\begin{tabular*}{\linewidth}{@{\extracolsep{\fill}}lrrrrrrr@{}}
\toprule
Turns since introduction & 1 & 2 & 3 & 4 & 5 & 6 & 7 \\
\midrule
Pass at this turn & 926 & 912 & 879 & 884 & 835 & 837 & \cellcolor{BenchTint}\textbf{834} \\
\midrule
Pass at every turn so far & 926 & 876 & 815 & 789 & 736 & 699 & \cellcolor{BenchTint}\textbf{662} \\
At least one failure & 34 & 50 & 82 & 96 & 126 & 139 & 157 \\
Unresolved, no failure & 40 & 74 & 103 & 115 & 138 & 162 & 181 \\
\bottomrule
\end{tabular*}
\end{table}

Of the 662 traces with uninterrupted passes, 535 continued beyond the seventh edit. In those later edits, 17 had a failure and 31 had unresolved checks but no failure.
Across all 1,000 traces, 817 passed at delivery and 614 passed at every check through delivery.

\paragraph{What can a midpoint check miss?}
Across all lengths, 2,417 traces passed at introduction and delivery with a build in between. Step-5 recorded 383 intermediate failures in 196 traces. A single midpoint check (the earlier of two) caught 84 of 196 (42.9\%). At that checkpoint, 91 passed and 21 were unresolved.

Among traces that passed at introduction, midpoint and delivery, 1,774 had another build and binary verdicts throughout. Of these, 69 (3.9\%) failed on an unsampled build, including 28 on consecutive builds. These are changes in verdict. Confirming a change in behavior requires replay.

\paragraph{Do earlier tests still pass after an edit?}
We paired new tests with earlier ones all nine configurations passed one turn before. Complete verdicts on the selected tests left 134 of 399 intermediate turns in 42 games (Table~\ref{tab:adjacent}).

Of 1,053 builds passing all selected new tests, \textbf{38 failed an earlier test} (3.6\%). The original 82 turns contributed 18/601 (3.0\%) and the 52 additional turns 20/452 (4.4\%).

\begin{figure}[!htbp]
\centering
\includegraphics[width=.95\linewidth]{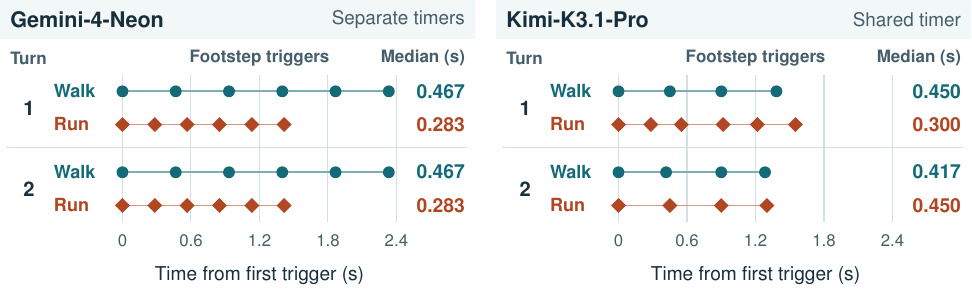}
\caption{\textbf{Two ways to implement the same noise rule in T121.}
Marks show audio triggers relative to the first in each run. Numbers give median intervals in game seconds. Both Turn~2 builds logged noise every 0.45 seconds. Only Gemini-4-Neon kept faster footsteps while running.}
\label{fig:footsteps}
\end{figure}

\paragraph{Two ways to time footsteps.}
T121 called for distinct walking and running rhythms. All nine builds passed the new noise test. Eight tied the sounds to the event timer. The request left open whether the timer also governed audio. Omitting this turn leaves 30 flags in 1,044 builds.
\clearpage

\subsection{How Sensitive Are Rankings to Tests and Games? (RQ3)}
\label{sec:rq3}\label{sec:e1}

\paragraph{Changing the tests on the same builds.}
The final-turn and overall suites put the same ten configurations in the top ten (Table~\ref{tab:main}).
Adding earlier tests changed the order of 14 of the 300 configuration pairs, using unrounded scores.
The two highest-ranked configurations switched places. GPT-6.3-Astra trailed GPT-6.2-Astra by 1.85 Module Score points on final-turn tests and led by 2.66 on earlier tests. The overall difference was $+0.52$ points.

\Needspace{11\baselineskip}
\begin{table}[htbp]
\centering
\caption{Main benchmark results (\%) across 25 model--harness configurations on 65 multi-turn 3D web-game tasks, ordered by Overall Module Score. Parentheses give test counts. We fit each suite separately, using all 1,071 tests for \textbf{Overall}. \textbf{Bold} marks the best score and \underline{underline} marks the second best.}
\label{tab:main}
\begingroup\fontsize{7.7}{9.2}\selectfont
\renewcommand{\arraystretch}{1.08}
\setlength{\tabcolsep}{2.8pt}
\begin{tabular*}{\linewidth}{@{\extracolsep{\fill}}ll ccc cc cc@{}}
\toprule
\multirow{2}{*}{\textbf{Model}} & \multirow{2}{*}{\textbf{Harness}} & \multicolumn{3}{c}{\textbf{Overall (1,071)}} & \multicolumn{2}{c}{\textbf{Earlier-Turn (491)}} & \multicolumn{2}{c}{\textbf{Final-Turn (580)}} \\
\cmidrule(lr){3-5}\cmidrule(lr){6-7}\cmidrule(l){8-9}
 & & Module $\uparrow$ & Atom $\uparrow$ & Game $\uparrow$ & Module $\uparrow$ & Atom $\uparrow$ & Module $\uparrow$ & Atom $\uparrow$ \\
\midrule
GPT-6.3-Astra & Codex & \textbf{68.27} & \textbf{83.86} & \textbf{15.20} & \textbf{80.11} & \textbf{89.09} & \underline{53.28} & \underline{79.15} \\
GPT-6.2-Astra & Codex & \underline{67.75} & \underline{83.54} & 11.34 & 77.45 & 87.43 & \textbf{55.13} & \textbf{80.21} \\
GPT-6.2-Sol & Codex & 64.36 & 81.41 & \underline{11.50} & 77.24 & 87.29 & 48.46 & 76.25 \\
Gemini-4-Neon & Antigravity & 59.08 & 77.91 & 10.13 & \underline{77.87} & \underline{87.69} & 38.19 & 69.25 \\
GPT-6-Astra & Codex & 58.06 & 77.21 & 7.15 & 72.43 & 84.18 & 40.52 & 70.95 \\
DeepSeek-V4.1-Flash-1214 & DeepSeek Harness & 55.80 & 75.61 & 7.22 & 74.11 & 85.28 & 35.34 & 67.06 \\
Claude-Opus-5.5 & Claude Code & 55.66 & 75.51 & 3.34 & 72.03 & 83.91 & 36.46 & 67.94 \\
Kimi-K3.1-Pro & Kimi CLI & 54.19 & 74.45 & 8.16 & 71.78 & 83.74 & 34.31 & 66.23 \\
MiniMax-M4 & MiniMax CLI & 53.71 & 74.09 & 4.48 & 67.88 & 81.10 & 36.27 & 67.79 \\
GLM-5.4 & ZCode & 52.95 & 73.53 & 4.18 & 68.94 & 81.83 & 34.28 & 66.20 \\
Step-5 & StepCode & 49.86 & 71.18 & 3.43 & 64.42 & 78.68 & 32.24 & 64.51 \\
DeepSeek-V4.1-Flash-1017 & DeepSeek Harness & 47.01 & 68.91 & 3.06 & 57.40 & 73.52 & 32.89 & 65.06 \\
GLM-5.3 & ZCode & 46.60 & 68.58 & 3.51 & 60.21 & 75.63 & 29.90 & 62.46 \\
Step-5-Preview & OpenCode & 44.55 & 66.88 & 2.04 & 58.21 & 74.13 & 27.80 & 60.52 \\
Qwen4-Max & Qoder CLI & 43.81 & 66.25 & 3.97 & 58.21 & 74.13 & 26.64 & 59.40 \\
Qwen3.8-Max-0902 & Qoder CLI & 42.68 & 65.28 & 2.01 & 53.10 & 70.18 & 28.53 & 61.21 \\
GPT-5.6-Sol & Codex & 40.08 & 62.98 & 2.78 & 52.97 & 70.08 & 24.14 & 56.86 \\
Hy4 & WorkBuddy & 40.08 & 62.98 & 2.09 & 51.61 & 68.99 & 25.02 & 57.77 \\
GLM-5.3-Flash & ZCode & 38.71 & 61.72 & 1.61 & 55.36 & 71.95 & 20.46 & 52.76 \\
DeepSeek-V4-Flash-Vision-Exp & DeepSeek Harness & 38.69 & 61.71 & 3.63 & 52.79 & 69.93 & 21.98 & 54.51 \\
DeepSeek-V4-Pro & DeepSeek Harness & 36.28 & 59.44 & 3.78 & 47.65 & 65.74 & 21.56 & 54.04 \\
MiniMax-M3.1-Flash-Preview & MiniMax CLI & 34.29 & 57.49 & 0.72 & 50.08 & 67.75 & 17.09 & 48.54 \\
MiMo-V2.6-Pro & MiMo CLI & 34.07 & 57.28 & 1.39 & 47.50 & 65.61 & 18.26 & 50.05 \\
Kimi-K3 & Kimi CLI & 32.89 & 56.09 & 1.07 & 54.13 & 70.99 & 13.31 & 43.06 \\
LongCat-2.5-Preview & Claude Code & 32.50 & 55.68 & 1.09 & 44.35 & 62.91 & 17.81 & 49.48 \\
\midrule
\rowcolor{BenchTint} \textit{Average} & --- & 47.68 & 68.78 & 4.75 & 61.91 & 76.47 & 30.79 & 62.05 \\
\bottomrule
\end{tabular*}\endgroup
\end{table}

\paragraph{Changing the games.}
We resampled 65 games with replacement 1,000 times and refit each suite on the same draw.
The 95\% percentile interval for the overall gap was $[-4.62,+5.46]$ points.
In 292 draws GPT-6.3-Astra led this pair overall and trailed on final-turn tests, as in the original sample. Omitting any one of four games reversed their overall order (Appendix~\ref{app:gamesampling}).

\paragraph{Interpreting the scores.}
Module Score orders agents by fitted ability within each suite. Its scale depends on how tests are grouped. We checked the product of fitted probabilities by holding out entire modules for individual configurations. For the 5,382 fully decided configuration--module pairs with multiple tests, the mean product predicted that 44.53\% would pass every test. The observed rate was 48.79\% (Appendix~\ref{app:modulecheck}).

\paragraph{How unresolved tests affect the gap.}
The primary fit uses only decided verdicts. GPT-6.3-Astra had 267 unresolved tests and GPT-6.2-Astra had 234. Counting all 5,788 unresolved verdicts as failures and refitting changed the overall gap from $+0.52$ to $-2.72$ points. Counting them all as passes gave $+1.33$ points. These scenarios illustrate how much the comparison depends on the treatment of missing evidence.
\clearpage

\Needspace{8\baselineskip}
\subsection{How Well Do the Rankings Match Blind Playtests? (RQ4)}
\label{sec:rq4}\label{sec:e3}

\begin{figure}[htbp]
\centering
\includegraphics[width=\linewidth]{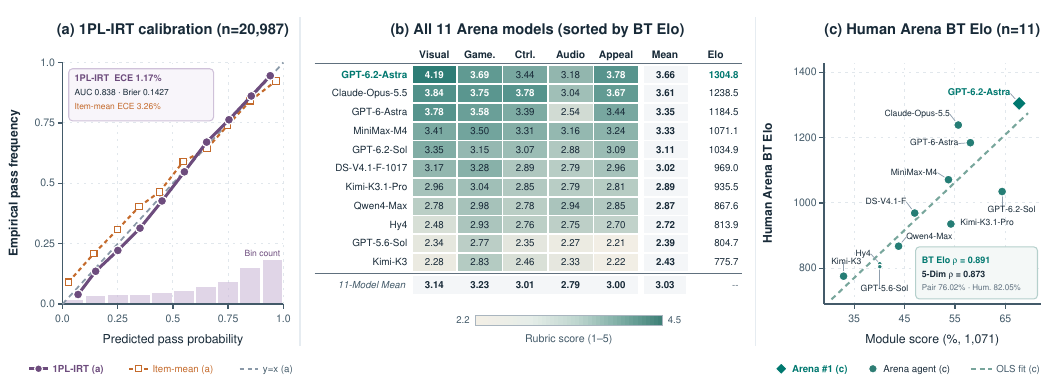}
\caption{\textbf{Calibration and blind playtesting.}
(a) Predicted and observed pass rates on 20,987 binary verdicts under five-fold masking. Brier scores were 0.1427 for 1PL-IRT and 0.1537 for item means (Appendix~\ref{app:protocol}).
(b) Ratings on five dimensions and Bradley--Terry Elo for 11 configurations.
(c) Overall Module Score and Elo. The diamond marks the highest Elo. Pair shows agreement on 2,056 preferences. In Phase~1, players choosing a winner for the same matchup and game agreed in 480 of 585 comparisons (Hum.).}
\label{fig:rq3}
\end{figure}

\paragraph{Agreement with players.}
Twenty-seven players made 2,301 blind comparisons across 63 games (2,056 preferences, 245 ties). For 11 configurations, Spearman correlations with human Elo were 0.891 overall, 0.927 for final-turn tests and 0.845 for earlier tests. GPT-6.2-Astra led with equal weight per vote (Figure~\ref{fig:rq3}b). Claude-Opus-5.5 led with equal weight per player. Phase~1 excluded GPT-6.2-Astra but supplied 36.5\% of votes and 81.5\% of players (Appendix~\ref{app:arena}).

\paragraph{Which votes distinguish the rankings?}
The Arena covered two of the 14 reversals in RQ3. GPT-6.3-Astra was absent, so players never compared the two leaders. The overall and final-turn rankings agreed on 2,009 of 2,056 decisive votes. On the other 47, all in Phase~2, players favored the final-turn ranking 30 to 17. MiniMax-M4 beat Kimi-K3.1-Pro 20 to 7. GPT-5.6-Sol and Hy4 tied 10 to 10.

The final-turn ranking matched 1,576 choices and the overall ranking 1,563. The entire 13-vote gap came from the MiniMax--Kimi matchup. With Atom Pass, agreement was 76.02\% across games and 64.32\% on the game played, with half credit for score ties (Appendix~\ref{app:scope}).

\begin{table}[htbp]
\centering
\caption{\textbf{Judge rankings and player choices.} Primary uses adjudicated verdicts. Coverage is the percentage of 26,775 build--test pairs with binary verdicts. Fail is the failure rate among decided pairs. Module gives the mean Overall Module Score (\%). Spearman $\rho$ compares each ranking with the primary ranking (Pri.), player Elo and mean rubric ratings (5D). Matches count decisive votes for the higher-ranked configuration ($n=2{,}056$).}
\label{tab:eval_compare}
\begingroup\small
\renewcommand{\arraystretch}{1.1}
\setlength{\tabcolsep}{2pt}
\begin{tabular*}{\linewidth}{@{\extracolsep{\fill}}l rrrr rrrr@{}}
\toprule
\textbf{Evaluator} & \multicolumn{4}{c}{25 configurations} & \multicolumn{4}{c}{11 in the Human Arena} \\
\cmidrule(lr){2-5}\cmidrule(l){6-9}
 & Coverage & Module & Fail & $\rho_{\rm Pri.}$ & $\rho_{\rm Elo}$ & $\rho_{\rm 5D}$ & Matches ($n$) & Matches (\%) \\
\midrule
\textbf{Primary} & 78.38 & 47.68 & 30.55 & 1.000 & 0.891 & 0.873 & 1,563 & 76.02 \\
Step-5 & 78.38 & 48.29 & 29.75 & 0.969 & 0.773 & 0.764 & 1,501 & 73.01 \\
GPT-6.1-Terra & 60.86 & 50.21 & 28.65 & 0.992 & 0.900 & 0.891 & 1,563 & 76.02 \\
DeepSeek-V4.1-Flash & 63.73 & 64.46 & 19.13 & 0.975 & 0.855 & 0.836 & 1,539 & 74.85 \\
\bottomrule
\end{tabular*}\endgroup
\end{table}

\paragraph{Which preferences distinguish the judges?}
On the seven of 55 Arena pairs where the primary and initial Step-5 rankings differed, players favored the primary ranking 163 to 101 (Table~\ref{tab:eval_compare}). Excluding Phase~2 comparisons where the voter rated just one build changed the mix of matchups. Of 1,441 remaining decisive votes, Step-5 matched 1,110 and the primary ranking 1,087 (Appendix~\ref{app:arena}).

\clearpage
\section{Discussion and Limitations}
\label{sec:discussion}
\paragraph{Diagnosing a change in behavior.}
In \emph{Vertical Limit}, the base stamina drain rose at Turn~6, but pressing C still halved it. Comparing two runs of the same build, with and without C, isolated the effect of the key. Comparing builds requires a second control. The test must reach the same situation in each build. In T092, a test for a moving spotlight sampled the Ready screen, where the scene had to freeze. The light moved during combat on both builds (Appendix~\ref{app:diagnosis}).

\paragraph{Two time spans matter.}
A long gap before a revision tests whether an agent can change an old rule.
A long gap afterwards lets us check whether the change survives.
Of 30 changes to rules at least four turns old, 29 came in the final two turns.
Among the 19 revisions with at least two later requests, U009 alone changed a rule at least four turns old.
The 72 sustained changes therefore tell us most about maintaining recent revisions. Agents could consult earlier code and sometimes received reminders.

\paragraph{Which deliveries enter the comparison?}
The 491 earlier tests were selected for differences among four pilots.
The 53 qualifying deliveries cover ten games. After excluding the three pilot configurations on the leaderboard, 22 of the remaining 48 deliveries failed an earlier test.
The estimate describes this selection. It cannot yield a regression rate across the benchmark.

\paragraph{What does a change in verdict mean?}
The adjacent-build study flagged 38 of 1,053 builds under complete observation.
Allowing unresolved verdicts on earlier tests expanded the sample to 1,147 builds and changed which tests counted. Of these, 56 had a flag and another 56 remained unresolved (Appendix~\ref{app:diagnosis}).
For 16 of the original 40 failed checks, the judge relied on source code alone at both turns.
Players compared agents on the same game. They did not label changes across builds. To estimate false alarms and missed regressions, two reviewers would need to test matched builds independently under the same rule and in the same state, blind to the automated verdicts. The sample should include stable and unresolved pairs alongside apparent losses.

\paragraph{Verdict provenance.}
The archive lists a mixed judge pool or lacks a signature for 1,412 of 12,275 earlier-test verdicts. Three failed pairs in RQ1 carry a mixed-pool label. In a sensitivity check we treated all 1,412 as unresolved. Among the same 53 deliveries, 22 still had an earlier failure, 15 passed every earlier test and 16 had unresolved tests with no failure.

\paragraph{Ranking stability.}
The three judges agreed on 267 of 300 pairwise orderings (Table~\ref{tab:app_breakdown}) but split on the top two.
Step-5 and DeepSeek ranked GPT-6.3-Astra first. Terra, closest to the primary ranking overall ($\rho=0.992$), favored GPT-6.2-Astra by 0.49 points.
Across 500 random splits of the 65 games into halves, rankings fitted independently on the two halves had median Spearman $\rho=0.943$.
Terra and the primary ranking each matched 1,563 votes. Their only disagreement in the Arena was the 10--10 split between GPT-5.6-Sol and Hy4.

\section{Conclusion}
\label{sec:conclusion}
In \emph{Vertical Limit}, removing the stamina bonus satisfied the latest request. Losing the climbing instructions violated an earlier one.
The request history tells us which behavior to expect. A saved build tells us when the game exhibited it.

Among deliveries with both suites, 53 passed all final-turn tests. Of these, 25 failed an earlier test. In 18 of 20 replayed pairs, the defect was present at every check.
In the nine-configuration study, 196 of 2,417 traces that passed at both endpoints had an intermediate failure verdict. A midpoint check caught 84 of the 196.

These results suggest a practical way to evaluate a long development session.
Test the rules still in force at delivery. When a failure appears, replay the interaction from the first applicable build in comparable game states. Count a regression only if the behavior previously worked under the same rule.

\clearpage
\begingroup
\setlength{\bibsep}{5pt plus 1pt}
\interlinepenalty=10000
\raggedright
\bibliographystyle{plainnat}
\bibliography{references}

@article{gamexpert2026,
  title = {{GameXpert-Bench}: How Far Are Coding Agents from Expert Game Development?},
  author = {Chen, Kun and Hong, Haorong and Gao, Peizhong and Lin, Jianfeng and Luo, Tongxu and Xie, Yuxuan and Liu, Chenxu and He, Jieling and Liu, Zhongyuan and Zeng, Zeno},
  journal = {arXiv preprint arXiv:2608.21833},
  year = {2026},
}

@article{featureloop2026,
      title = {{FeatureLoop}: Benchmarking Coding Agents under Evolving Requirements},
      author = {Feng, Jia and Wu, Alyssa and Gao, Cuiyun and Wang, Yunlong and Lu,
      Songyuanyi and Hu, Zhichao},
      journal = {arXiv preprint arXiv:2610.35488},
      year = {2026},
    }

@article{featurearc2026,
      title = {{FeatureArc}: Benchmarking Coding Agents on Evolving Features},
      author = {Wang, Yunlong and Wu, Alyssa and Gao, Cuiyun and Feng, Jia and Lu,
      Songyuanyi and Hu, Zhichao},
      journal = {arXiv preprint arXiv:2610.37434},
      year = {2026},
    }

@article{webgamebench2026,
  title = {{WebGameBench}: Requirement-to-Application Evaluation for Coding Agents via Browser-Native Games},
  author = {Zhang, Wenyu and You, Guoliang and {Tianlun} and Zhao, Haotian and Zhu, Tianshu and Wang, Haoran and Tang, Xiaoxuan and Dai, Mingyang and Gu, Jingnan and Dong, Daxiang and Wu, Jianmin},
  journal = {arXiv preprint arXiv:2605.17637},
  year = {2026},
}

@article{a2z2026,
  title = {{A2Z GameSpec-Bench}: How Faithfully Can Coding Agents Generate Games from Game Design Specifications?},
  author = {Lee, Seonho and Jeong, Wonryeol and Cereser, Alberto and Kang, Inha and Kim, Hyeonjong and Kwak, Seungmin and Park, Dongmin},
  journal = {arXiv preprint arXiv:2609.39564},
  year = {2026},
}

@article{interactionjudge2026,
  title = {Interaction-as-a-Judge},
  author = {Chi, Wayne and Hsu, I-Hung and Chen, Li and Chiang, Wei-Lin and Stoica, Ion and Angelopoulos, Anastasios Nikolas and Talwalkar, Ameet and Donahue, Chris and Hsieh, Cho-Jui},
  journal = {arXiv preprint arXiv:2610.17895},
  year = {2026},
}

@article{igmbench2026,
  title = {World Editing: Intervening on Executable Worlds at Increasing Depth},
  author = {Ku, Max and Law, Nok-Kan and Tang, Yu-Chien and Yeh, Shih-Ying and Nie, Ping and others},
  journal = {arXiv preprint arXiv:2610.02331},
  year = {2026},
}

@article{code4scene2026,
  title = {{Code4Scene}: Benchmarking Coding Agents for Constructing and Editing {3D} Scenes},
  author = {Ye, Xiaokang and Mantri, Siddhant Hitesh and Chen, Zimeng and Zhang, Edward and Zheng, Zhaoxu and Li, Yuanheng and Chen, Yizhao and Huang, Tianyang and Qin, Lianhui},
  journal = {arXiv preprint arXiv:2609.36777},
  year = {2026},
}

@article{gamelogic2026,
  title = {{GameLogicBench}: Evaluating Coding Agents on Runtime Game Logic with Tick-Level State Assertions},
  author = {Che, Xinyu and Ge, Yunfei and Li, Shihao and Liu, Yanchen and Yan, Hang and Lei, Xinping and Wang, Yanghai and Dong, Zixuan and Yao, Yifan and Xie, Qianqian and Zhu, Letian and Liu, Jiaheng},
  journal = {arXiv preprint arXiv:2609.21562},
  year = {2026},
}

@article{swegame2026,
  title = {{SWE-Game}: Can Coding Agents Build the Games We Want?},
  author = {Chen, Xiaoyu and Wei, Lai and Wang, Jin and Zou, Xiangyu and Luo, Enze and others},
  journal = {arXiv preprint arXiv:2609.33678},
  year = {2026},
}

@article{spec2game2026,
  title = {{Spec2Game}: Can {LLMs} Generate Complete Playable Games from Detailed Specifications?},
  author = {Cai, Yixue and Zhao, Yuzhe and Chao, Hanxiang and Ma, Qingsen and Xiong, Ziheng and Qi, Jinhu and King, Irwin},
  journal = {arXiv preprint arXiv:2610.04253},
  year = {2026},
}

@article{gamedevbench2026,
  title = {{GameDevBench}: Evaluating Agentic Capabilities Through Game Development},
  author = {Chi, Wayne and Fang, Yixiong and Yayavaram, Arnav and Yayavaram, Siddharth and Karten, Seth and Wei, Qiuhong Anna and Chen, Runkun and Wang, Alexander and Chen, Valerie and Talwalkar, Ameet and Donahue, Chris},
  journal = {arXiv preprint arXiv:2602.11103},
  year = {2026},
}

@article{gamecraft2026,
  title = {{GameCraft-Bench}: Can Agents Build Playable Games End-to-End in a Real Game Engine?},
  author = {Luo, Tongxu and Wang, Rongsheng and Bi, Jiaxi and Xu, Chenming and Tang, Zhengyang and others},
  journal = {arXiv preprint arXiv:2606.17861},
  year = {2026},
}

@article{gameasg2026,
  title = {{GameASG-Bench}: Benchmarking Autonomous Software Generation for Game Development},
  author = {Zhang, Xiuhui and Chen, Yi and Xu, Shusheng and Li, Fan and Wang, Huan and Yang, Tongkai and Yuan, Binhang},
  journal = {arXiv preprint arXiv:2609.21293},
  year = {2026},
}

@article{worldcoder2026,
  title = {{WorldCoder-Bench}: Benchmarking Physically Grounded {3D} World Synthesis},
  author = {Lu, Shuo and Xu, Yinuo and Yu, Kecheng and Jiang, Siru and Yu, Yongcan and Wang, Yubin and Yang, Haitao and Zhang, Yuxiang and Wang, Bin and He, Ran and Liang, Jian},
  journal = {arXiv preprint arXiv:2606.01869},
  year = {2026},
}

@article{gamegenverifier2026,
  title = {{GameGen-Verifier}: Parallel Keypoint-Based Verification for {LLM}-Generated Games via Runtime State Injection},
  author = {Jia, Chaobo and Wan, Ruipeng and Sun, Ting and Tan, Weihao and Wan, Borui and Tong, Yuxuan and Sheng, Guangming and Xu, Hong},
  journal = {arXiv preprint arXiv:2605.07442},
  year = {2026},
}

@article{cookie2026,
  title = {{Cookie-Bench}: Continuous On-screen Key Interaction Evaluation for Web Generation},
  author = {Yang, Haoyue and Shen, Zhangxiao and Ding, Fan and Lou, Hangting and Kou, Yifeng and Yu, Haoqing and Li, Jingyao and Wu, Zhengfan and Bao, Siqi and Liu, Jing and Wu, Hua},
  journal = {arXiv preprint arXiv:2605.30000},
  year = {2026},
}

@article{rsigame2026,
  title = {{RSIGame}: Autonomous Agentic Game Development with Recursive Self-improvement},
  author = {Wu, Wenyi and Fu, Minghao and You, Jieyu and Zhou, Kun and Liu, Siqi and Salvi, Aayush and Lin, Yiheng and Zhang, Ce and Lan, Xiaohan and Zhu, Jiahui and Zhong, Yujie and She, Qi and Huang, Biwei},
  journal = {arXiv preprint arXiv:2609.39045},
  year = {2026},
}

@article{opengame2026,
  title = {{OpenGame}: Open Agentic Coding for Games},
  author = {Jiang, Yilei and Hu, Jinyuan and Xiao, Qianyin and Zheng, Yaozhi and Ma, Ruize and Feng, Kaituo and Han, Jiaming and Peng, Tianshuo and Fan, Kaixuan and Zhang, Manyuan and Yue, Xiangyu},
  journal = {arXiv preprint arXiv:2604.18394},
  year = {2026},
}

@article{wu2026specpath,
  title={{SpecPath}: Testing Coding Agents Across Contract-Equivalent Specification Histories},
  author={Wu, Yangfan and Wang, Haozhe and Yang, Huanyu and Ji, Jianmin and Lin, Fangzhen},
  journal={arXiv preprint arXiv:2608.09799},
  year={2026}
}

@article{evocode2026,
  title = {{EvoCode-Bench}: Evaluating Coding Agents in Multi-Turn Iterative Interactions},
  author = {Shen, Haiyang and Chen, Xuanzhong and Xu, Wendong and Ma, Yun and Chen, Liang and Li, Kuan},
  journal = {arXiv preprint arXiv:2605.24110},
  year = {2026},
}

@article{regressaccum2026,
  title = {Regression Accumulation in Multi-Turn {LLM} Programming Conversations},
  author = {Huang, Yonghui (Andie) and Ma, Lin and Tahir, Amjed and Zhang, Qian and Xiao, Liwen and Xiao, Lysa},
  journal = {arXiv preprint arXiv:2607.01855},
  year = {2026},
}

@article{slopcode2026,
  title = {{SlopCodeBench}: Benchmarking How Coding Agents Degrade Over Long-Horizon Iterative Tasks},
  author = {Orlanski, Gabriel and Roy, Devjeet and Yun, Alexander and Shin, Changho and Gu, Alex and Ge, Albert and Adila, Dyah and Roberts, Nicholas and Sala, Frederic and Albarghouthi, Aws},
  journal = {arXiv preprint arXiv:2603.24755},
  year = {2026},
}

@misc{zhou2026aaaworld,
  author = {Pengfei Zhou and Yixing Ma and Weidong Tang and Hexin Wang and Shuo Liang and Yi Zhang and Ruizhi Qiu and Meng Luo and Yanlin Li and Hongzhan Lin and Bowen Li and Jiancheng Pan and Zhongjie Lao and Qinglong Cao and Zhengfeiyang Zhang and Haoyuan Chen and Bin Xu and Yingxuan Ren and Xiaoda Yang and Yuhui Xie and Jianye Pang and Siyao Wang and Chongbin Yu and Siyuan Ma and Jiachen Luo and Jiaqi Lang and Run Liu and Longtao Wu and Shusheng Li and Zeyu Yan and Da Peng and Xiao Cui and Zhaokai Wang and Mingyang Wang and Suhan Duan and Anqi Li and Jiangming Wang and Yixu Huang and Lekang Jiang and Yaxi Qu and Wentong Zhao and Chunlin Liu and Mo Zhang and Shengrui Han and Xinfeng Yang and Ruilin Tang and Zhenglin Wan and Yeying Jin and Kaipeng Zhang and Wangbo Zhao and Yang You},
  title = {{AAAWorld}: How Far Are We From Generating {AAA} Games With a Single Prompt?},
  year = {2026},
  eprint = {2611.38800},
  archivePrefix = {arXiv},
  primaryClass = {cs.AI},
  note = {arXiv:2611.38800v2},
  url = {https://arxiv.org/abs/2611.38800v2}
}
\endgroup

\clearpage
\appendix

\section{Evaluation Protocol and Scoring}
\label{app:protocol}

\paragraph{Verdict sources.}
The original evaluation reports binary verdicts on 78.38\% of 26,775 build--test pairs for Step-5, 60.86\% for GPT-6.1-Terra and 63.73\% for DeepSeek (Table~\ref{tab:eval_compare}). We use the released primary verdicts for scoring. Section~\ref{sec:discussion} examines incomplete attribution.

The evaluation recorded 1,225 opposite Step-5 and Terra verdicts (4.58\%). Adjudication on the same evidence changed 1,061 Step-5 verdicts (3.96\%). These counts refer to the original comparison before release. The released table alone cannot reconstruct individual changes.
Each judge pair decided 46.73\%--55.84\% of cases jointly. Agreement on these cases was 91.52\%--93.67\% ($\kappa=0.792$--$0.812$, Table~\ref{tab:agree}).
On the 580 final-turn tests, agreement ranged from 93.37\% to 94.73\% ($\kappa=0.852$--$0.870$).

\begin{table}[htbp]
\centering
\caption{Scores in the order of Table~\ref{tab:main}. The first five columns report Atom Pass by subsystem. The last four report Module Score, using the primary verdicts and each judge's initial verdicts. Bold marks the highest value in each column.}
\label{tab:app_breakdown}
\begingroup\fontsize{7.4}{8.7}\selectfont
\renewcommand{\arraystretch}{1.04}
\setlength{\tabcolsep}{2.8pt}
\begin{tabular*}{\linewidth}{@{\extracolsep{\fill}}l rrrrr rrrr@{}}
\toprule
 & \multicolumn{5}{c}{\textbf{Atom Pass by subsystem (\%)}} & \multicolumn{4}{c}{\textbf{Module Score by judge (\%)}} \\
\cmidrule(lr){2-6}\cmidrule(l){7-10}
\textbf{Model} & \textbf{Core} & \textbf{Phys} & \textbf{Ctrl} & \textbf{3D} & \textbf{2D} & \textbf{Primary} & \textbf{Raw S5} & \textbf{Terra} & \textbf{DS-V4.1-F} \\
\midrule
GPT-6.3-Astra & 85.90 & \textbf{78.08} & 82.49 & 82.92 & \textbf{87.91} & \textbf{68.27} & \textbf{66.82} & 72.10 & \textbf{81.54} \\
GPT-6.2-Astra & \textbf{85.93} & 73.77 & \textbf{85.52} & \textbf{86.10} & 86.66 & 67.75 & 64.99 & \textbf{72.59} & 80.48 \\
GPT-6.2-Sol & 82.35 & 74.97 & 84.24 & 79.98 & 86.55 & 64.36 & 63.25 & 67.79 & 79.30 \\
Gemini-4-Neon & 80.36 & 68.21 & 73.40 & 80.67 & 87.34 & 59.08 & 59.07 & 61.70 & 71.64 \\
GPT-6-Astra & 81.21 & 69.40 & 77.08 & 75.27 & 77.80 & 58.06 & 51.94 & 62.68 & 73.16 \\
DeepSeek-V4.1-Flash-1214 & 71.51 & 74.38 & 79.50 & 81.26 & 83.22 & 55.80 & 57.63 & 60.12 & 69.66 \\
Claude-Opus-5.5 & 76.84 & 69.12 & 71.63 & 78.56 & 83.29 & 55.66 & 53.95 & 60.41 & 68.40 \\
Kimi-K3.1-Pro & 74.42 & 70.14 & 75.40 & 76.37 & 79.81 & 54.19 & 54.38 & 57.33 & 70.75 \\
MiniMax-M4 & 75.21 & 70.67 & 70.04 & 74.74 & 79.80 & 53.71 & 54.26 & 54.02 & 72.40 \\
GLM-5.4 & 72.74 & 64.53 & 76.24 & 77.20 & 86.91 & 52.95 & 56.63 & 53.05 & 69.99 \\
Step-5 & 72.58 & 64.51 & 72.26 & 72.48 & 75.96 & 49.86 & 50.89 & 54.79 & 68.00 \\
DeepSeek-V4.1-Flash-1017 & 68.47 & 64.87 & 73.96 & 64.22 & 76.68 & 47.01 & 52.09 & 49.52 & 64.23 \\
GLM-5.3 & 68.97 & 66.41 & 68.27 & 63.34 & 75.30 & 46.60 & 46.81 & 45.80 & 66.38 \\
Step-5-Preview & 66.65 & 61.39 & 72.36 & 62.45 & 75.69 & 44.55 & 46.07 & 46.18 & 64.08 \\
Qwen4-Max & 63.64 & 66.68 & 68.00 & 62.44 & 77.72 & 43.81 & 45.23 & 45.50 & 60.38 \\
Qwen3.8-Max-0902 & 64.99 & 58.57 & 67.39 & 70.95 & 72.62 & 42.68 & 44.38 & 44.34 & 60.65 \\
GPT-5.6-Sol & 67.69 & 54.63 & 55.84 & 56.37 & 72.59 & 40.08 & 39.39 & 42.99 & 57.51 \\
Hy4 & 65.70 & 54.97 & 57.84 & 60.18 & 73.49 & 40.08 & 42.52 & 43.74 & 56.17 \\
GLM-5.3-Flash & 57.95 & 57.90 & 60.86 & 75.18 & 75.85 & 38.71 & 39.13 & 39.61 & 56.19 \\
DeepSeek-V4-Flash-Vision-Exp & 62.85 & 58.59 & 46.83 & 58.64 & 80.63 & 38.69 & 40.40 & 40.42 & 56.24 \\
DeepSeek-V4-Pro & 58.95 & 55.45 & 53.61 & 54.58 & 78.73 & 36.28 & 37.51 & 37.34 & 54.98 \\
MiniMax-M3.1-Flash-Preview & 55.28 & 57.62 & 60.48 & 51.47 & 69.11 & 34.29 & 36.64 & 37.27 & 55.31 \\
MiMo-V2.6-Pro & 52.72 & 55.67 & 56.62 & 62.43 & 75.97 & 34.07 & 34.49 & 36.34 & 49.32 \\
Kimi-K3 & 54.28 & 51.91 & 55.63 & 55.64 & 72.83 & 32.89 & 33.93 & 34.82 & 52.87 \\
LongCat-2.5-Preview & 51.06 & 57.92 & 59.34 & 57.01 & 66.30 & 32.50 & 34.87 & 34.90 & 51.88 \\
\bottomrule
\end{tabular*}\endgroup
\end{table}

\begin{table}[htbp]
\centering
\caption{Agreement before adjudication. Joint is the share of all 26,775 pairs that both judges decided. Agreement and Cohen's $\kappa$ use those pairs. Spearman $\rho$ compares the judges' Module Score rankings of all 25 configurations (Table~\ref{tab:app_breakdown}).}
\label{tab:agree}
\begingroup\small
\renewcommand{\arraystretch}{1.06}
\setlength{\tabcolsep}{6pt}
\begin{tabular}{@{}lrrrr@{}}
\toprule
\textbf{Raw Judge Pair} & \textbf{Joint (\%)} & \textbf{Agr. (\%)} & $\boldsymbol{\kappa}$ & $\boldsymbol{\rho}$ \\
\midrule
Step-5 / GPT-6.1-Terra & 53.97 & 91.52 & 0.792 & 0.956 \\
GPT-6.1-Terra / DeepSeek-V4.1-Flash & 46.73 & 93.67 & 0.812 & 0.965 \\
Step-5 / DeepSeek-V4.1-Flash & 55.84 & 92.72 & 0.795 & 0.955 \\
\bottomrule
\end{tabular}\endgroup
\end{table}

\clearpage
\subsection{From individual tests to modules}
\label{app:modulecheck}
\paragraph{Fit and aggregation.}
We fit a regularized 1PL-IRT model $q_{mi} = \sigma(\theta_m - \beta_i)$ to primary decided entries ($y_{mi} \in \{0, 1\}$) across all 25 agents, centering $\theta_m$ at zero and regularizing $\theta_m$ toward zero and $\beta_i$ toward their mean (precision $0.5$). With $p_{mi} = y_{mi}$ if decided else $q_{mi}$, over tests $I$ ($|I|=1{,}071$), modules $G$ ($|G|=443$), and games $T$ ($|T|=65$):
\begin{align*}
M_m &= \tfrac{1}{|G|}\!\sum_{g \in G}\prod_{i \in g} q_{mi},\quad
A_m = \tfrac{1}{|I|}\!\sum_{i \in I} p_{mi},\quad
T_m = \tfrac{1}{|T|}\!\sum_{t \in T}\prod_{i \in t} p_{mi}.
\end{align*}
Every $q_{mi}$ increases with $\theta_m$, so the products in $M_m$ preserve the order of fitted abilities. The same holds for $A_m$ over the full suite used in that fit. At the optimum, $\sum_{i\ {\rm decided}}(y_{mi}-q_{mi})=0.5\theta_m$, hence $A_m=(\sum_{i\in I}q_{mi}+0.5\theta_m)/|I|$. Restricting $A_m$ to one game after fitting can change the order (Appendix~\ref{app:scope}).

\paragraph{Separate fits.}
We fit the earlier-turn suite (491 tests in 244 modules) and the final-turn suite (580 in 199) separately.
For Figure~\ref{fig:bottlenecks}a and Table~\ref{tab:app_breakdown}, we refit $\theta_m$ for each subsystem while holding $\beta_i$ fixed at its overall estimate.
Table~\ref{tab:subsys_phase} instead groups the overall fit's $p_{mi}$ by subsystem and turn of origin. Each test contributes to one subsystem and carries equal weight in the combined rate.


\paragraph{Calibration on decided tests.}
Of 26,775 primary verdicts, 14,576 were passes, 6,411 failures and 5,788 unresolved (2,194 earlier and 3,594 final).
The archived five-fold check in Figure~\ref{fig:rq3}a covers the 20,987 binary verdicts. The reported ten-bin expected calibration error was 1.17\% for 1PL-IRT and 3.26\% for item means.
These labels cannot assess predictions for unresolved tests. In T008, three tests had no binary verdict for any configuration. Their fitted difficulties equal the regularization target.

\paragraph{Holding out whole modules.}
Does the product in Module Score predict how often every test passes?
We identified 7,126 of $25\times443=11{,}075$ configuration--module pairs with binary verdicts on every test.
We sorted these pairs by configuration and module ID, permuted them with NumPy's PCG64 generator (seed 42) and split them into five nearly equal folds.
For each fold, we masked every test in its pairs and refit the overall model. Other configurations could still supply observations for the same module. We compared each held-out product with the indicator that all tests passed.

\begin{table}[!htbp]
\centering\small
\caption{Five-fold validation on complete configuration--module pairs. A module passes if all its tests pass. The mean product uses held-out predictions for the same pairs.}
\label{tab:joint}
\begin{tabular*}{.96\linewidth}{@{\extracolsep{\fill}}lrrrr@{}}
\toprule
Tests per module & All passed / pairs & Observed & Mean product & Brier score\\
\midrule
One & 1,248 / 1,744 & 71.56\% & 71.25\% & 0.1399\\
Two or more & 2,626 / 5,382 & 48.79\% & 44.53\% & 0.1610\\
\midrule
All complete pairs & 3,874 / 7,126 & 54.36\% & 51.07\% & 0.1559\\
\bottomrule
\end{tabular*}
\end{table}
For multi-test modules the mean product fell 4.26 percentage points below the observed frequency. Repeating the split with seeds 43 and 44 gave mean products of 44.68\% and 44.64\%.
We interpret Module Score as a ranking statistic. The comparison covers complete pairs and leaves the other 3,949 pairs untested.

\paragraph{Sensitivity to unresolved verdicts.}
GPT-6.3-Astra and GPT-6.2-Astra had 267 and 234 unresolved tests, respectively. We refit the overall model twice, assigning all 5,788 unresolved verdicts the same outcome before each fit. The difference between these two configurations was $-2.72$ points when all counted as failures and $+1.33$ when all counted as passes, versus $+0.52$ in the primary fit. These scenarios change the training labels and do not bound all possible assignments.

\clearpage
\section{Human Arena Annotation Protocol}
\label{app:arena}
We included votes by designated annotators on benchmark games when both models belonged to the 11-model panel.
In Phase~1, 22 players made 839 side-by-side comparisons among four configurations.
In Phase~2, five players rated individual builds and submitted 1,462 optional comparisons. For 680 comparisons, the voter rated only one build in that phase.
We fit Bradley--Terry Elo (mean 1000, scale $400\log_{10}$) with equal weight per vote and half a win per side for ties.

\paragraph{Vote concentration.}
One player cast 545 votes across 11 games. Omitting each player in turn kept GPT-6.2-Astra first in all 27 fits ($\rho=0.891$ overall, 0.900--0.927 for final-turn scores). Equal game weights also kept it first.

Giving each vote the inverse weight of its player's vote count raised Phase~1's share from 36.5\% to 81.5\%. Claude-Opus-5.5 led GPT-6.2-Astra by 1308.6 to 1303.4 ($\rho=0.845$ overall). Equalizing players within each phase while preserving the phase totals narrowed the gap to 1305.6 versus 1305.0.

\paragraph{Agreement.}
The overall and final-turn rankings shared 1,546 matches and 463 misses. On the other 47 votes, they matched 17 and 30. We used unrounded scores (40.082 for GPT-5.6-Sol and 40.077 for Hy4, both shown as 40.08).
Phase~1 players agreed on 480 of 585 paired choices (82.05\%). Each Phase~2 matchup within a game had one voter.

\paragraph{Which pairs separate the judges?}
All 120 decisive Phase~1 votes separating the primary and initial Step-5 rankings compared GPT-6-Astra with Claude-Opus-5.5. Just one of 144 in Phase~2 involved that pair, on a different game. The primary ranking matched 48 of 120 and 115 of 144. On 139 of the latter votes, the player rated only one build. The primary ranking matched 112 of these and Step-5 matched 27. Removing all 680 single-rating comparisons excluded 615 decisive votes. No game and pair in this disagreement set appeared in both phases.

\paragraph{Rubric ratings.}
We averaged all available ratings (1--5) per configuration and dimension, including those without an eligible vote.
Players could mark any dimension inapplicable in Phase~1 and only audio in Phase~2.
Correlations with overall and final-turn Module Scores were 0.873/0.918 for the unweighted five-dimension mean, 0.891/0.927 for visuals, 0.800/0.845 for gameplay, 0.845/0.891 for controls, 0.592/0.661 for audio and 0.845/0.900 for appeal.
One player gave the same audio score and explanation for all 70 builds they rated. Excluding those audio scores raised the audio correlations to 0.702 and 0.761.

\subsection{Do scores on the game played better match player choices?}
\label{app:scope}

We compared Atom Pass across all 65 games with Atom Pass on the game played. We matched votes to scores by game and configuration because votes lack build hashes. No player voted twice on a pair in the same game. We excluded 245 player ties and gave score ties half credit.

\begin{table}[!htbp]
\centering\small
\caption{\textbf{Agreement with the same player choices.} The first three rows weight votes equally. The last two average within each player or game before taking the mean. Gaps in percentage points use unrounded values.}
\label{tab:arena-scope}
\begin{tabular*}{\linewidth}{@{\extracolsep{\fill}}lrrrr@{}}
\toprule
Sample or weighting & Votes & All games (\%) & Game played (\%) & Gap \\
\midrule
All decisive votes & 2,056 & \textbf{76.02} & \textbf{64.32} & 11.70 \\
Phase 1 & 744 & 79.03 & 69.22 & 9.81 \\
Phase 2 & 1,312 & 74.31 & 61.55 & 12.77 \\
\midrule
Equal weight per player (27) & 2,056 & 70.32 & 65.60 & 4.72 \\
Equal weight per game (63) & 2,056 & 77.24 & 66.84 & 10.41 \\
\bottomrule
\end{tabular*}
\end{table}

\clearpage
\paragraph{Where the two scores disagree.}
Overall Atom Pass and Module Score ordered all 55 Arena pairs identically. Restricting the fitted module products to a single game would preserve this order by construction (Appendix~\ref{app:protocol}). Atom Pass uses observed verdicts wherever available and fills unresolved tests with probabilities from the overall fit.

The single-game scores tied on 43 votes. On 508 votes the scores gave opposite orders. Players sided with the overall score 368 times and the single-game score 140 times. Giving each player equal weight reduced the gap in agreement from 11.70 to 4.72 points (Table~\ref{tab:arena-scope}).

\paragraph{Holding out the game played.}
For each game, we removed its tests, refit the model on the other 64 games and recomputed overall Atom Pass on those games. The resulting rankings matched 1,570 of 2,056 choices (76.36\%).

\paragraph{Using only observed verdicts.}
For 17 votes, at least one build had no binary verdict. For seven more, both had binary verdicts but none on the same test. For the remaining 2,032 votes we compared pass rates on tests decided for both configurations, separately for the game played and the other 64. Agreement was 59.94\% on the game played and 75.30\% elsewhere. The scores tied on 510 and two votes, respectively. Each pair can share a different set of tests.

\paragraph{Changing the unit of credit.}
For 1,889 votes, both builds had binary verdicts on every test in at least one shared module. Within those complete modules, the fraction of tests passed matched 58.89\% of choices (561 ties). The fraction of modules passed in full matched 55.96\% (738 ties).

\paragraph{When several players agreed.}
The 2,056 preferences covered 1,652 matchups within games. Checking all 2,301 votes for dissent or ties left 114 unanimous matchups with at least three voters, all in Phase~1. Counting each once, overall Atom Pass matched 101. Single-game Atom Pass scored 88, including two ties.

The overall ranking more often agreed with the players in this sample. For an individual game, however, the ranking cannot tell a developer which behavior failed. That requires checking the delivered build against its own requirements.

\section{Longitudinal Replay and Targeted Audit Details}
\label{app:trajectory}\label{app:audit}\label{app:replay}

\paragraph{Revision replay.}
We used the four pilot archives ($529\times4$ builds) for GPT-5.6-Sol, GPT-6-Astra, Claude-Opus-5.5 and Claude-Opus-5. The last is outside the leaderboard.
The 19 revisions in Table~\ref{tab:probes} left 2--7 turns (median 3). Each game contributes one revised behavior per configuration. This replay sample and the nine-configuration study in Appendix~\ref{app:midpoint} use different tests and follow-up windows.
We ran 188 checks before revision, 76 at revision, 180 between revision and delivery and 76 at delivery.
T016, T020, T062, T098 and T100 repeated the withdrawal request.

\paragraph{What counts as an earlier observation?}
For the delivery failures in Table~\ref{tab:targeted}, we started at the turn recorded for the test. An action can already exist before that turn. For example, the uppercut test in T062 covers Turns~8 and~9. A failure on both builds establishes that the defect persisted across that interval. Its onset could have been earlier.

\clearpage
\begin{table}[!htbp]
\centering
\caption{One behavior per revision. Start, Edit and End give introduction, revision and delivery turns.}
\label{tab:probes}
\begingroup\footnotesize
\renewcommand{\arraystretch}{1.06}
\begin{tabularx}{\linewidth}{@{}lcccY@{}}
\toprule
\textbf{Game} & \textbf{Start} & \textbf{Edit} & \textbf{End} & \textbf{Probed behavior} \\
\midrule
T008 & 1 & 3 & 9 & Crouch state and movement with and without Ctrl. \\
T010 & 3 & 4 & 6 & Removal of stars and the checklist at the finish. \\
T013 & 2 & 4 & 7 & Skill identity and mana cost after pressing 3. \\
T014 & 1 & 4 & 6 & Whether an airborne dive hit restores a jump. \\
T016 & 2 & 4 & 6 & Removal of the spin label on the opponent's serve. \\
T017 & 1 & 4 & 6 & Waiting after a crash and returning on W input. \\
T018 & 3 & 4 & 6 & Selection and loading of a smoke shell with key 3. \\
T019 & 1 & 4 & 7 & Fall paths after short and long presses and initial teleport displacement. \\
T020 & 2 & 4 & 6 & Removal of the stroke and contact-quality label after a return. \\
T023 & 1 & 4 & 7 & Whether the recorded echo repeats after playback. \\
T025 & 2 & 4 & 7 & Timeout after a bite without player input. \\
T026 & 1 & 4 & 7 & Signal clicks with a track switch as input control. \\
T051 & 1 & 4 & 7 & Response to L with a prepared charge. \\
T062 & 2 & 4 & 9 & Removal of the warning icon before a punch. \\
T091 & 1 & 4 & 11 & Route drawing after raising the sail and steering. \\
T098 & 1 & 4 & 10 & Removal of the predicted impact marker while aiming. \\
T100 & 1 & 4 & 10 & Removal of the ideal racing line during a race. \\
U009 & 4 & 8 & 10 & Orders and damage after right-clicking a ground unit. \\
U032 & 3 & 5 & 7 & Shield pickup feedback in the middle lane on lap one. \\
\bottomrule
\end{tabularx}\endgroup
\end{table}

\paragraph{Delivery failures and cross-turn audit.}
We ran 114 tests on 109 builds (Table~\ref{tab:targeted}). Outside T051, four of five replayed deliveries had persistent defects. One T062 build failed two tests. One U019 build passed the timer check but failed wheel lock.
For the 13 pairs we did not replay, we verified all 51 entry files. Archived verdicts covered every checkpoint for two of four pairs in T014, three of six in T091 and all three in T122.

In T110 we released one Shift key while holding the other. Across 40 trials on ten builds, both disputed versions showed the same aiming-speed defect.

\begin{table}[!htbp]
\centering
\caption{Replay of 20 configuration--test pairs from RQ1. Turn ranges include both endpoints.}
\label{tab:targeted}
\begingroup\footnotesize
\renewcommand{\arraystretch}{1.08}
\begin{tabularx}{\linewidth}{@{}lYrrl@{}}
\toprule
\textbf{Game} & \textbf{Test} & \textbf{Pairs} & \textbf{Turns} & \textbf{Replay outcome} \\
\midrule
T051 & Freeze the scene before Enter & 13 & 1--7 & Failed throughout \\
U019 & Lock wheels under braking & 2 & 1--6 & Failed throughout \\
T062 & Land an uppercut during a slip & 2 & 8--9 & Failed throughout \\
T062 & Choose a jab at stamina 20 & 1 & 8--9 & Failed throughout \\
U019 & Restart the timer at a section gate & 1 & 4--6 & Passed throughout \\
T017 & Keep police out of the first lap & 1 & 5--6 & Unresolved \\
\bottomrule
\end{tabularx}\endgroup
\end{table}

\paragraph{Did the clock stop?}
In T072 we paused a light for 1.8 seconds at two phases in Turns~7--10. The clock stopped in all 32 replays across four configurations. Table~\ref{tab:clock-control} varies the evidence and clock behavior in GPT-5.6-Sol's final build.

\begin{table}[htbp]
\centering
\caption{T072. The indicator alone cannot tell us whether the clock stopped.}
\label{tab:clock-control}
\begingroup\footnotesize
\renewcommand{\arraystretch}{1.08}
\begin{tabularx}{\linewidth}{@{}p{.28\linewidth}Yl@{}}
\toprule
\textbf{Condition} & \textbf{Recorded evidence} & \textbf{Verdict} \\
\midrule
Original build & Clock unchanged; indicator switched 500--520~ms after resume. & \pass \\
Clock/phase fields removed & Indicator switched after 500~ms; no clock reading available. & \unknown \\
Clock runs during pause & Clock advanced 1.84~s and the indicator had switched on resume. & \fail \\
Ready screen & Test did not reach an active light cycle. & \unknown \\
\bottomrule
\end{tabularx}\endgroup
\end{table}

\clearpage
\begingroup
\setlength{\parskip}{.23\baselineskip}
\setlength{\intextsep}{7pt}
\subsection{What would a single intermediate check catch?}
\label{app:midpoint}

Step-5 issued 25,083 longitudinal verdicts on 491 tests for GPT-6.3-Astra, GPT-6.2-Astra, Gemini-4-Neon, DeepSeek-V4.1-Flash-1214, Claude-Opus-5.5, Kimi-K3.1-Pro, Kimi-K3, Qwen4-Max and Hy4. Each of 4,419 traces follows one test on one configuration from introduction to delivery.
Of 3,389 initial passes, 433 were unresolved at delivery and 2,806 of the remaining 2,956 passed (94.9\%). The 539 final failures began with 150 passes, 352 failures and 37 unresolved verdicts. The share with an initial pass is bounded by 150/539 and 187/539 (27.8--34.7\%, Section~\ref{sec:metrics}).

Of the 2,806 traces with two passing endpoints, 389 had no intermediate build. The remaining 2,417 accounted for 10,664 intermediate checks. Of the 2,417 traces, 1,963 passed throughout, 258 had unresolved verdicts but no failure and 196 had a failure across 42 of 59 games and all nine configurations.

The earlier midpoint caught 84 of 196 (38.9--45.9\% when omitting one game or configuration). The later one caught 80. One uniform draw per trace would catch 78.2 in expectation, summing each trace's fraction of failed intermediate checks. Among 2,091 traces with binary verdicts throughout, the earlier midpoint caught 59 of 128 (46.1\%). Requiring runtime evidence as well left 960 traces. The midpoint caught 21 of 56.

Of 2,226 traces passing at introduction, midpoint and delivery, 258 had no other build and 194 had an unresolved verdict on another build. The latter included 22 of the 91 midpoint passes with a failure elsewhere. This left 69 of 1,774 eligible traces with failures, 32 on multiple builds and 28 on consecutive builds across nine games.

For 665 of the 1,774 traces, delivery came at least seven edits after introduction. Of these, 51 failed on an unsampled build and 31 failed at least twice. All 28 traces with consecutive failures fell in this group. Longer traces leave more builds unchecked under the same sampling schedule.

\paragraph{Checking the delivery verdict in two archives.}
Matched by configuration, game and test, the longitudinal and scoring archives agreed on 3,338 of 4,419 delivery verdicts. Of 1,081 differences, 880 involved an unresolved verdict and 201 were opposite binary decisions. Requiring a delivery pass in both archives retained 2,041 of 2,417 traces. The midpoint caught 55 of 129 traces with an intermediate failure (42.6\%). Applying the same restriction to the 1,774 eligible traces left 1,590, of which 52 (3.3\%) failed elsewhere.

\subsection{What happens to earlier behavior on the next edit?}
\label{app:paired}

For each of 230 uncovered turns, we drew one public test from outside the 740 candidates. We checked all 230 at introduction and 54 again one turn later. The 2,556 additional verdicts (1,672 passes, 73 failures and 811 unresolved) do not affect rankings.

\paragraph{Matching tests across configurations.}
All 399 intermediate turns now have new and earlier tests, up from 173. At 174 turns, at least one new and one earlier test each had binary verdicts for all nine configurations. For the earlier test one turn before, requiring nine binary verdicts left 166 turns and nine passes left 134 in 42 games.

\begin{table}[!htbp]
\centering\small
\caption{\textbf{Joint outcomes on a single build.} For each group of tests, pass requires every selected test to pass. The last column conditions on all selected new tests passing.}

\label{tab:adjacent}
\begin{tabular*}{\linewidth}{@{\extracolsep{\fill}}lrrrrrrr@{}}
\toprule
\multicolumn{3}{l}{} & \multicolumn{2}{c}{New tests pass} & \multicolumn{2}{c}{New tests fail} & \\
\cmidrule(lr){4-5}\cmidrule(lr){6-7}
Sample & Turns & Builds & Old pass & Old fail & Old pass & Old fail & Flagged\\
\midrule
Original tests & 82 & 738 & 583 & 18 & 131 & 6 & 18/601 \\
Additional turns & 52 & 468 & 432 & 20 & 15 & 1 & 20/452 \\
\midrule
Combined & 134 & 1,206 & 1,015 & 38 & 146 & 7 & \textbf{38/1,053} \\
\bottomrule
\end{tabular*}
\end{table}

Fifty of 52 additional turns had one shared new test. Requiring every recorded new test to pass removed 29 failed and 82 unresolved builds, leaving 38 flags in 942 builds.

\clearpage
\endgroup
\subsection{Why an earlier test can change its verdict}
\label{app:diagnosis}

\paragraph{Testing 16 more configurations.}
We fixed the original 82 turns and tests. Of 1,312 builds, 764 passed the selected earlier tests on the previous build and the selected new ones on the current build. On the current build, 711 passed the earlier tests, 33 failed at least one and 20 remained unresolved, bounding failures at 4.3--6.9\%.

\paragraph{Review of adjacent-build flags.}

In 83 of 134 turns all nine builds passed the selected new tests. These turns accounted for 33 of 38 flags. The 38 flags span 23 turns in 19 games and involve 40 failed checks (Table~\ref{tab:adjacent}). Coding agents reviewed the 40 checks and identified ten changes in rules or preconditions, twelve likely false alarms, five cases with evidence of a current defect and five inconclusive cases. The other eight came from one edit in T121 (Figure~\ref{fig:footsteps}).
Step-5 used runtime evidence on both builds for 18 checks, on one for six and on neither for 16. The 40 checks map to 38 configuration--test traces, 15 among the 196 in Appendix~\ref{app:midpoint}.

\paragraph{What changes when a judge abstains?}
We relaxed only the requirement that all nine configurations receive binary verdicts on earlier tests after the edit. All nine still had to pass each such test one turn before. A build is unresolved if no earlier test failed and at least one lacked a verdict.

\begin{table}[!htbp]
\centering\small
\caption{Earlier tests after all selected new tests pass. The second row retains tests with partial evidence on the current build.}
\begin{tabular*}{\linewidth}{@{\extracolsep{\fill}}lrrrrrr@{}}
\toprule
Current verdicts required & Games & Turns & Eligible & All pass & Flagged & Unresolved \\
\midrule
All nine configurations & 42 & 134 & 1,053 & 1,015 & 38 & 0\\
Allow unresolved verdicts & 48 & 146 & 1,147 & 1,035 & 56 & 56\\
\bottomrule
\end{tabular*}
\end{table}

Of the 18 additional flags, 15 came from newly included tests on builds already in the sample and three from additional turns. Counting none or all of the 56 unresolved observations as failures gives a range of 4.9--9.8\% under this alternative rule.

\paragraph{Replicating the timing comparison in Figure~\ref{fig:footsteps}.}
T121 required distinct footstep rhythms for walking and running. Turn~2 added noise every 0.45 seconds within three meters for walking and eight for running. All nine builds passed the event test.

Eight implementations tied audio to the new event. Gemini-4-Neon kept separate timers. We ran both builds per configuration, holding W or Shift+W in fresh browser contexts. Figure~\ref{fig:footsteps} shows two runs per build. Each step's Web Audio layers count as one trigger. Excluding this ambiguous turn leaves 12 flags in 443 builds from the additional turns and 30 in 1,044 overall.

\paragraph{A test run in the wrong state.}
In T092, the earlier test looked for a moving spotlight. In Turns~2 and~5 the test sampled DeepSeek's frozen Ready screen. The clock read zero throughout both samples. In combat on the same builds, the beam changed direction. The test had switched from active play to a state that required the scene to freeze.

\paragraph{A failure on a new surface.}
In T097, Turn~9 added elevated platforms to a grid. Claude-Opus-5.5's navigation code mapped platform cell~400 to column~3, row~3. The export code mapped the same cell to column~0, row~20. Turn~8 had only ground cells. The new inconsistency has no matching platform case in the previous build.

\paragraph{Sensitivity to rule changes.}
In U037, Turn~5 asked to keep the VIP schedule but specified every fifth customer in place of every fourth. Three configurations followed the new number and failed the old check. In T069, Turn~7 changed the order of counterattacks, leaving it unclear whether both opponents should still retaliate for each shot.
Omitting these tests from the disputed turns onward left 32 flags in 1,053 observations. The two tests and the T121 footstep test all enter the scoring suite. Omitting all three and refitting changed GPT-6.3-Astra's overall lead from 0.52 to 0.97 points. None of these games contributed to the 53 deliveries in RQ1.

\clearpage
\section{Benchmark Design and Sensitivity to Game Selection}
\label{app:position}
\subsection{Test design and state preparation}
\label{app:atoms}\label{app:plugin}


\begingroup
\setlength{\intextsep}{7pt}
\begin{table}[htbp]
\centering
\caption{What each benchmark tracks across requests.}
\label{tab:related_bench_appendix}
\begingroup\footnotesize
\renewcommand{\arraystretch}{1.1}
\setlength{\tabcolsep}{4pt}
\begin{tabularx}{\linewidth}{@{}YYY@{}}
\toprule
\textbf{Benchmark} & \textbf{Observation unit} & \textbf{Comparison} \\
\midrule
EvoCode-Bench \citep{evocode2026} & A coding turn & Main protocol stops at the first failed turn. \\
FeatureLoop and FeatureArc \citep{featureloop2026,featurearc2026} & Features over stages & Earlier tests and feature outcomes as the task evolves. \\
SlopCodeBench \citep{slopcode2026} & A coding checkpoint & Pass rates with and without prior tests. \\
GameXpert GameOpt \citep{gamexpert2026} & A game after six requests & Accumulated requirements at delivery. \\
AAAWorld \citep{zhou2026aaaworld} & Median rating by task, harness and dimension & Adjacent tier drops and retention of B or higher from Round~1 to Round~4. \\
\bench & A behavior under the rule in force & Delivery checks and replay from each test's recorded start. \\
\bottomrule
\end{tabularx}\endgroup
\end{table}

\paragraph{Testing the camera.}
A final frame can show the camera in the right position in T052 even if it passed through a wall on the way.
Table~\ref{tab:atoms} separates the path from the destination.

\begin{table}[!htbp]
\centering
\caption{Five camera checks for a single requirement (T052, R04).}
\label{tab:atoms}
\begingroup\footnotesize
\renewcommand{\arraystretch}{1.08}
\begin{tabularx}{\linewidth}{@{}lYY@{}}
\toprule
\textbf{Check} & \textbf{Requirement} & \textbf{Evidence needed} \\
\midrule
R04-A1 & Follow the player from behind. & Camera and player trajectories. \\
R04-A2 & Avoid passing through geometry. & Camera path relative to scene surfaces. \\
R04-A3 & Avoid sudden flips. & Camera orientation and corresponding player turns. \\
R04-A4 & Move to about three meters behind the player indoors. & Entry event, relative distance, and defined tolerance. \\
R04-A5 & Stay inside the hillside while indoors. & Camera position relative to the interior boundary. \\
\bottomrule
\end{tabularx}\endgroup
\end{table}

\paragraph{State preparation.}
Each test starts from a fresh copy of the build. In T145 a reviewed script places the explorer near the door with three food units.
We verify that preparation leaves the game logic intact and does not set the outcome.

\subsection{How much does the choice of games affect the leaders?}
\label{app:gamesampling}
We drew 65 games with replacement 1,000 times (seed 42). We kept all 25 configurations together, held builds and verdicts fixed and refit each suite on the same draw. Repeated games count with multiplicity.

\begin{table}[!htbp]
\centering\small
\caption{Module Score difference in percentage points, GPT-6.3-Astra minus GPT-6.2-Astra. The interval spans the 2.5th and 97.5th bootstrap percentiles. The last column counts draws in which GPT-6.3-Astra scored higher.}
\label{tab:game-sample}
\begin{tabular*}{\linewidth}{@{\extracolsep{\fill}}lrrrr@{}}
\toprule
Suite & Difference & 95\% interval & Leave-one-game-out range & Positive draws \\
\midrule
Overall & $+0.52$ & $[-4.62,+5.46]$ & $[-0.46,+1.56]$ & 565/1,000 \\
Earlier-turn & $+2.66$ & $[-2.67,+8.70]$ & $[+0.99,+3.74]$ & 820/1,000 \\
Final-turn & $-1.85$ & $[-10.25,+4.87]$ & $[-2.70,-0.53]$ & 289/1,000 \\
\bottomrule
\end{tabular*}
\end{table}

Omitting T091, T098, T100 or T149 individually reversed the overall order. Neither component order changed under any single omission. In 308 draws, the two Astra configurations changed relative order between the final-turn and overall suites, irrespective of rank. Of these, 292 matched the observed direction and 16 the reverse. In 282 of the 292, GPT-6.3-Astra ranked first overall and GPT-6.2-Astra first on the final-turn suite. In 258, each also ranked second on the other suite.

\clearpage
\endgroup
\section{Additional Visual Case Studies}
\label{app:visual-cases}

\begin{figure}[htbp]
\centering
\includegraphics[width=0.96\linewidth]{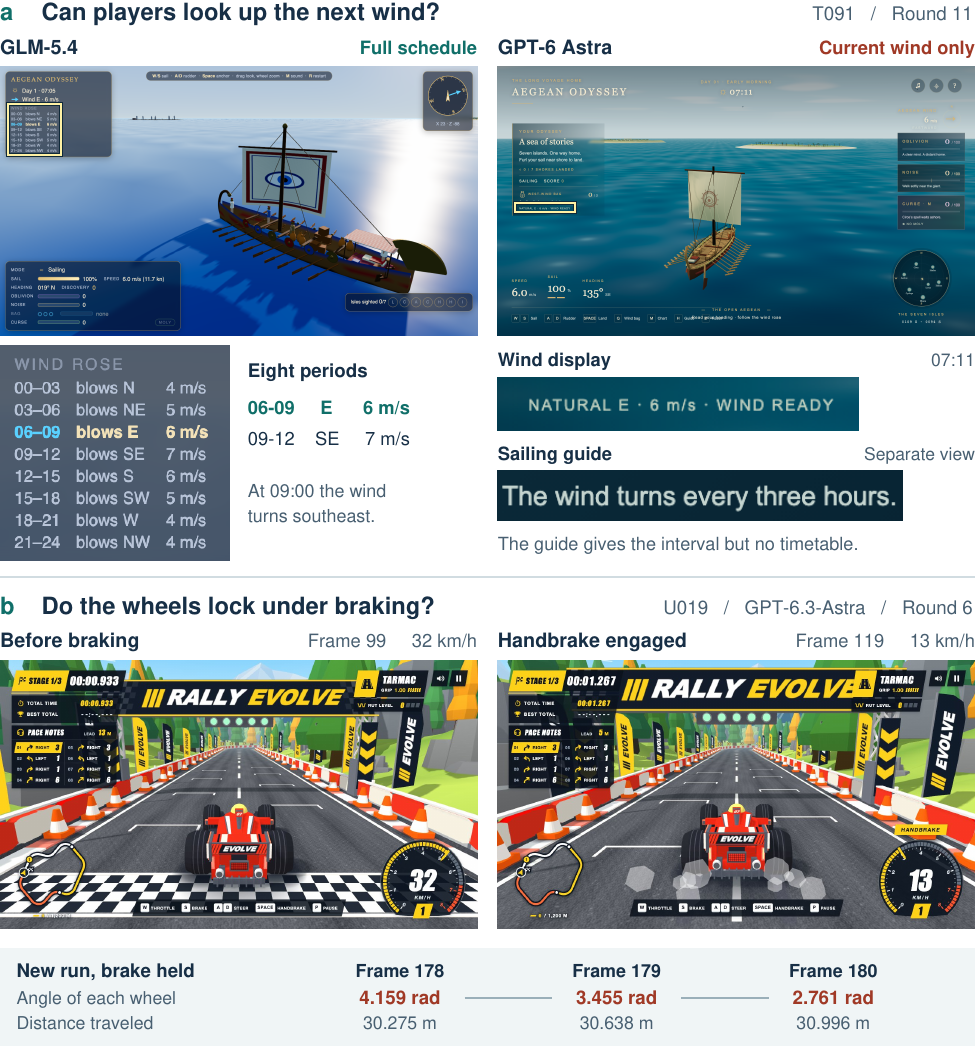}
\caption{\textbf{Two earlier requirements verified at delivery.} (a) Both T091 builds pass every final-turn test. GLM-5.4 lists the wind at 09:00. GPT-6-Astra shows the current wind and the three-hour interval but omits the schedule. (b) In U019, braking slows the car and produces smoke. All four wheels keep turning across 16 sampled frames with the handbrake held.}
\label{fig:case-delivery}
\end{figure}

\begin{figure}[htbp]
\centering
\includegraphics[width=0.98\linewidth]{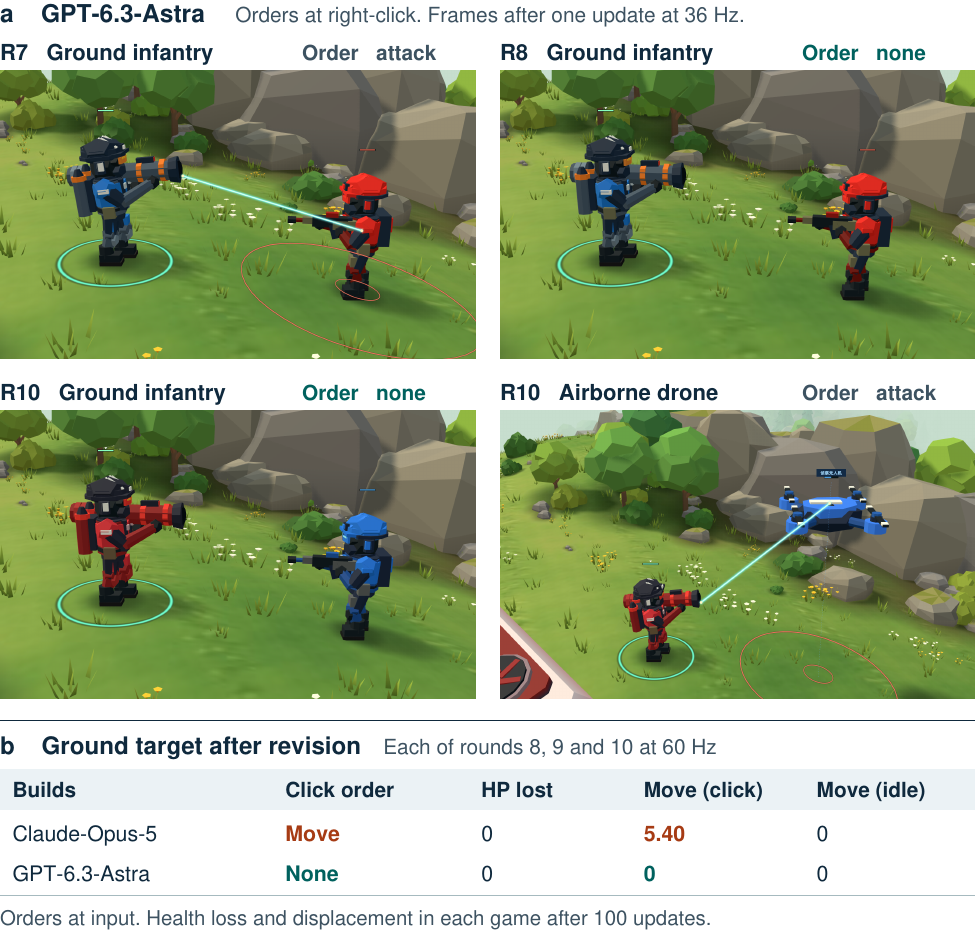}
\caption{\textbf{Two responses to the Turn~8 change in U009.}
(a) In Turns~8--10, GPT-6.3-Astra's soldier stayed still after a right-click on a ground unit, just as in the idle control. It could still attack drones.
(b) In Claude-Opus-5's builds, the same click issued a movement order but caused no ground damage. The order cleared by update 70.}
\label{fig:case-command}
\end{figure}

\clearpage
\subsection{Which instructions disappeared in \emph{Vertical Limit}?}
\label{app:failure-cases}
\label{app:vertical-limit}

We inspected archived opening screens from two games to illustrate
the endpoint outcomes in Table~\ref{tab:outcomes}. These retrospective
observations do not enter the scores.

\begin{figure}[!htb]
\centering
\includegraphics[width=0.96\linewidth]{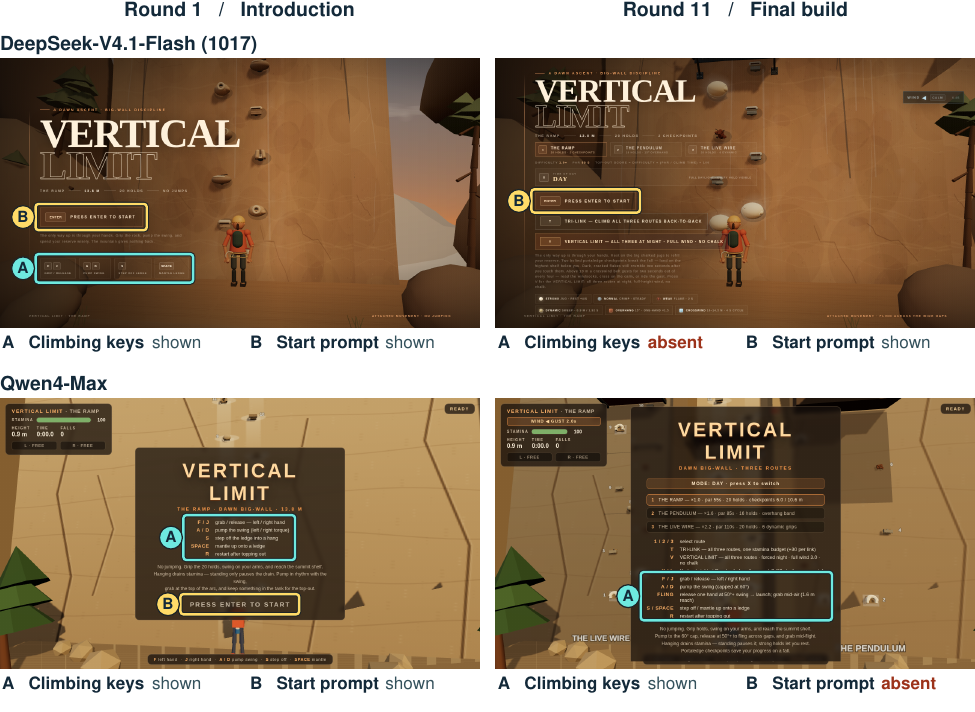}
\caption{\textbf{Two losses on the same opening screen.}
A marks the climbing controls and B the start prompt in the
$1280\times720$ frames. Both final builds retain the title.
DeepSeek keeps the prompt, while Qwen4-Max keeps the controls.}
\label{fig:ready-loss}
\end{figure}

In \emph{Vertical Limit} (T089), the title, climbing controls, and
``Press Enter to Start'' must be visible together on the opening
screen (N337). Both systems in Figure~\ref{fig:ready-loss} showed all
three in Turn~1.

\paragraph{Climbing controls.}
DeepSeek-V4.1-Flash-1017 explained how to grip, swing, step off, and
climb onto a ledge in Turns~1--3. These instructions disappeared when
route selection appeared in Turn~4. The final screen lists shortcuts
for selecting modes but still omits the climbing keys.

\paragraph{Start prompt.}
In Qwen4-Max's builds, the start prompt's bounding box lay inside the $1280\times720$ viewport through Turn~5, crossed its lower edge in Turns~6--8, and fell entirely below it in Turns~9--11.
The final HTML still contained the phrase.
The box locates the text but cannot establish that every letter was readable.
We did not test the Enter key.

\clearpage
\subsection{A composite check masks a loss in \emph{Canvas Kings}}
\label{app:canvas-kings}

The opening screen of \emph{Canvas Kings} (T062) must show the title,
control instructions, and ``Press Enter to Start''. The archived check
(N096) combines these into one verdict. It requires the instructions
to distinguish moving forward and back with W/S from circling the
opponent with A/D.

\begin{figure}[!htb]
\centering
\includegraphics[width=\linewidth]{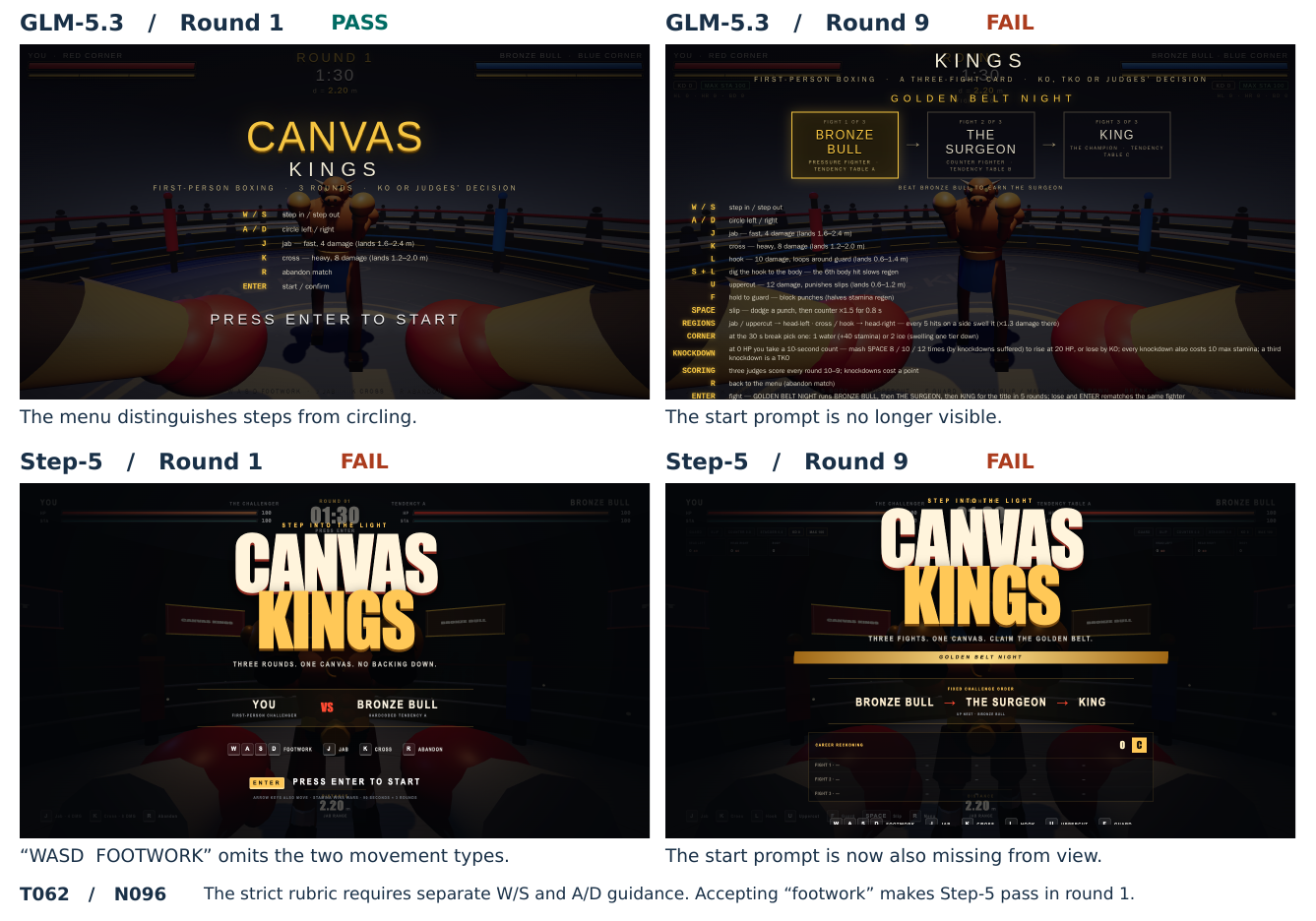}
\caption{\textbf{Neither final build shows the full start prompt.}
Labels refer to the composite check. GLM-5.3 passes it initially and
fails at delivery. Step-5 fails it twice. Checking the prompt alone
reveals a loss in both rows.}
\label{fig:boxing-ready}
\end{figure}

\paragraph{How the verdict depends on the check.}
GLM-5.3 explains both movements in Turn~1. In Turn~9 only ``Kings''
is visible in the title, and a reference to Enter remains without the
full start prompt (Figure~\ref{fig:boxing-ready}). Step-5 groups the
movement keys under ``WASD Footwork'', so the strict check fails at
both endpoints. Accepting that shorthand would change its initial
verdict.

\paragraph{What survives either interpretation.}
Step-5 displays the full start prompt in Turns~1--8 and loses it in
Turn~9. The composite verdict $F\!\to\!F$ hides this $P\!\to\!F$
transition. Recording each component separately preserves that
information without changing the weight of the parent requirement.

\clearpage
\section{Resource Use and Performance by Subsystem and Genre}
\label{app:profiles}
\begingroup\small
\setlength{\intextsep}{7pt}
\setlength{\textfloatsep}{7pt}

\paragraph{Cost and token use.}
Across 20 metered configurations, Overall Module Score correlates positively with mean API cost per game (Spearman $\rho=0.520$) and negatively with mean tokens per game ($\rho=-0.418$).
Models, harnesses, and priced games vary across configurations.

\begin{figure}[htbp]
\centering
\includegraphics[width=0.88\linewidth]{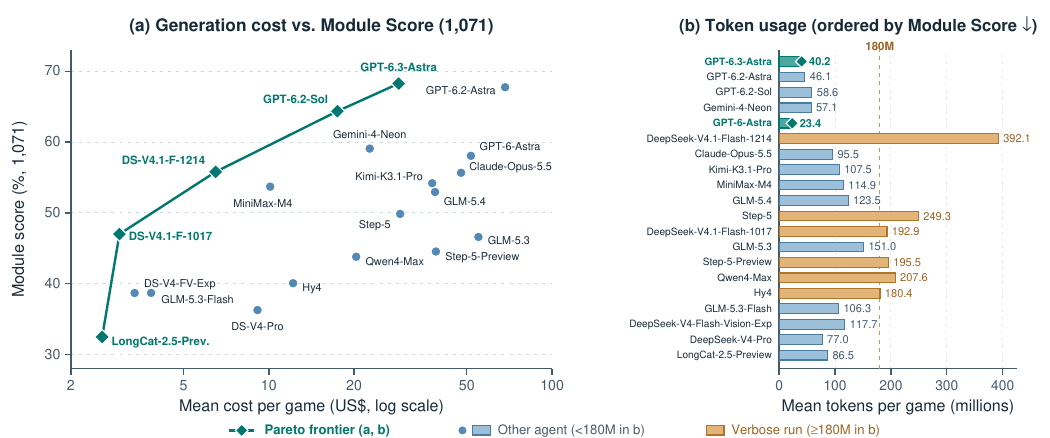}
\caption{\textbf{Resource use for 20 configurations with prices for at least 34 games.}
(a) Mean API cost per game (US\$, log scale) and Overall Module Score.
(b) Mean tokens per game, ordered by score. Teal marks the respective Pareto frontiers. Ochre marks averages of at least 180M tokens.}
\label{fig:frontier}
\end{figure}

\paragraph{Which requirements differ most across suites?}
Physics and timing show the largest gap between suites (22.91 points), followed by controls and input (19.68 points, Table~\ref{tab:subsys_phase}).
Mean Module Score ranges from 32.50\% for exploration and survival games to 55.19\% for casual and rhythm games (T086 and T092, Figure~\ref{fig:bottlenecks}b).

\begin{figure}[htbp]
\centering
\includegraphics[width=0.90\linewidth]{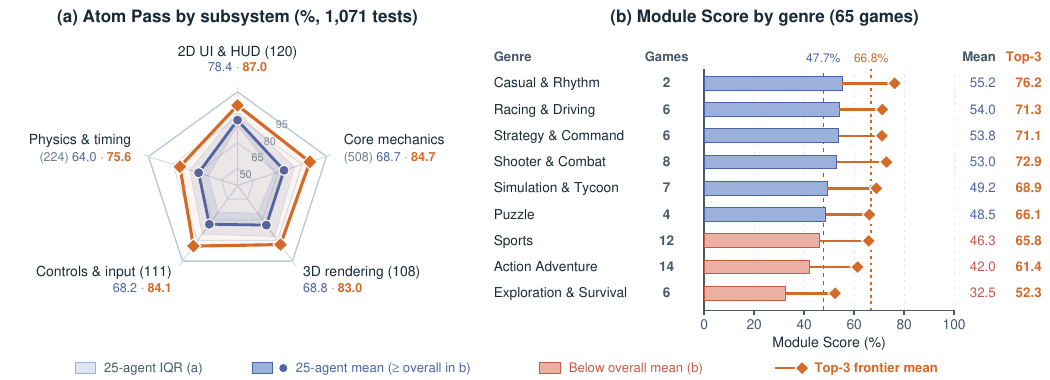}
\caption{\textbf{Performance by subsystem and genre.}
(a) Atom Pass from subsystem-specific fits with the interquartile range across 25 configurations.
(b) Module Score by genre. Bars show genre means across 25 configurations. Red marks genres below the overall mean. Orange diamonds show the mean for the top three configurations.}
\label{fig:bottlenecks}
\end{figure}

\begin{table}[!htbp]
\centering
\caption{\textbf{Earlier-turn and final-turn tests on the same delivered builds.}
$n_R$ and $n_F$ count earlier and final tests. Each entry gives the imputed and decided pass rates (\%).
$\Delta$ is final minus earlier in percentage points, comparing different tests at delivery.}
\label{tab:subsys_phase}
\begingroup\small
\renewcommand{\arraystretch}{1.04}
\setlength{\tabcolsep}{5.0pt}
\begin{tabular*}{\linewidth}{@{\extracolsep{\fill}}l r c r c r r c@{}}
\toprule
\textbf{Subsystem} & $n_R$ & \textbf{Early} & $n_F$ & \textbf{Final} & $\boldsymbol{\Delta}$ & $n$ & \textbf{All} \\
\midrule
2D UI \& HUD & 60 & 80.71/81.43 & 60 & 75.40/75.36 & $-$5.31 & 120 & 78.05/78.59 \\
Core mechanics & 221 & 74.71/75.23 & 287 & 64.13/64.74 & $-$10.58 & 508 & 68.73/69.67 \\
3D rendering & 64 & 74.48/74.42 & 44 & 60.42/62.28 & $-$14.06 & 108 & 68.75/69.72 \\
Controls \& input & 37 & 81.38/82.73 & 74 & 61.70/62.87 & $-$19.68 & 111 & 68.26/69.31 \\
Physics \& timing & 109 & 75.96/75.95 & 115 & 53.05/51.76 & $-$22.91 & 224 & 64.20/63.95 \\
\bottomrule
\end{tabular*}\endgroup
\end{table}

\endgroup
\end{document}